\documentclass[showpacs,showkeys,aps,prb, longbibliography, 10pt,reprint,floatfix,
]{revtex4-2}

\usepackage{bm}

\usepackage{mathtools}
\usepackage{placeins}

\newcommand{\Ms}{M_{\mathrm{s}}}
\newcommand{\ii}{\mathrm{i}}
\newcommand{\sgn}{\operatorname{sgn}}
\newcommand{\dd}{\mathrm{d}}

\usepackage{dcolumn}
\usepackage{amsmath,amssymb}
\usepackage{mathdots}
\usepackage{natbib}
\usepackage{soul,color}
\usepackage{graphicx}
\usepackage[note-name]{notes2bib}
\usepackage{mathptmx}
\usepackage[normalem]{ulem}
\usepackage{xcolor}
\definecolor{layoutyellow}{RGB}{200,155,0}
\usepackage[breaklinks=true,colorlinks=true,linkcolor=blue,urlcolor=blue,citecolor=blue]{hyperref}
\begin{document}

\title[SWs in SAF and SFM]{Spin Waves in Dipolarly Coupled Synthetic Magnetic Nanostripes
}

\author{Sara Memarzadeh$^1$}
\email{sara.memarzadeh@amu.edu.pl}
\author{Olena Tartakivska$^2$}
 \author{Kacper Brzuszek$^3$}
\author{Carmine Autieri$^1$}
\author{Maciej Krawczyk$^2$}
\email{maciej.krawczyk@amu.edu.pl}
 \author{Jaros{\l}aw W. K{\l}os$^2$}
 \email{klos@amu.edu.pl}

 \affiliation{$^1$International Research Centre Magtop, Institute of Physics, Polish Academy of Sciences, Aleja Lotników 32/46, 02-668 Warsaw, Poland}
 \affiliation{$^2$Institute of Spintronics and Quantum Information, Faculty of Physics and Astronomy, Adam Mickiewicz University, Uniwersytetu Poznańskiego 2, 61-614 Poznań, Poland}
\affiliation{$^3$Independent Researcher, Prudnik, Poland}

\date{\today}

\begin{abstract}
Synthetic magnetic structures offer a way to tailor spin-wave dynamics through the relative alignment of their constituent layers.
Here, we study two stacked CoFeB nanostripes coupled across a nonmagnetic spacer solely by dipolar interactions, in both the synthetic ferromagnetic (SFM) and synthetic antiferromagnetic (SAF) configurations.
Shape anisotropy favors magnetization along the stripe axes, and a field sequence, enabled by modifying only the stripe-end geometry, provides access to either configuration at zero applied field.
Quantization across the stripe width, together with dipolar pinning, sustains dynamic interlayer coupling even at zero longitudinal wave vector, where it vanishes for uniformly precessing extended films, and gives rise to acoustic (A) and optical (O) modes.
We combine numerical simulations and an analytical bilayer model to determine how the multimode spectra evolve with stripe width, stripe thickness, and spacer thickness.
The A--O splitting remains large for spacers much thicker than those used in exchange-coupled structures, yet in thick SFM stripes it is suppressed for higher-order modes despite finite interstripe coupling. In the SAF, the nonreciprocal dipolar interaction makes the transverse mode profiles asymmetric, with a continuous phase variation across the stripe width.
Polarization-resolved ferromagnetic resonance calculations show that the two configurations favor different mode families and that, in the SAF, this symmetry breaking makes antisymmetric modes visible under uniform excitation.
The magnetic state of a single bilayer can thus be used to tune both its spin-wave spectrum and its resonance response.
\end{abstract}

                              
 \maketitle

\section{\label{sec: introduction}Introduction}

\begin{figure*}[htp!]
\centering
\begin{tabular}{c}
\includegraphics[width=0.99\linewidth]{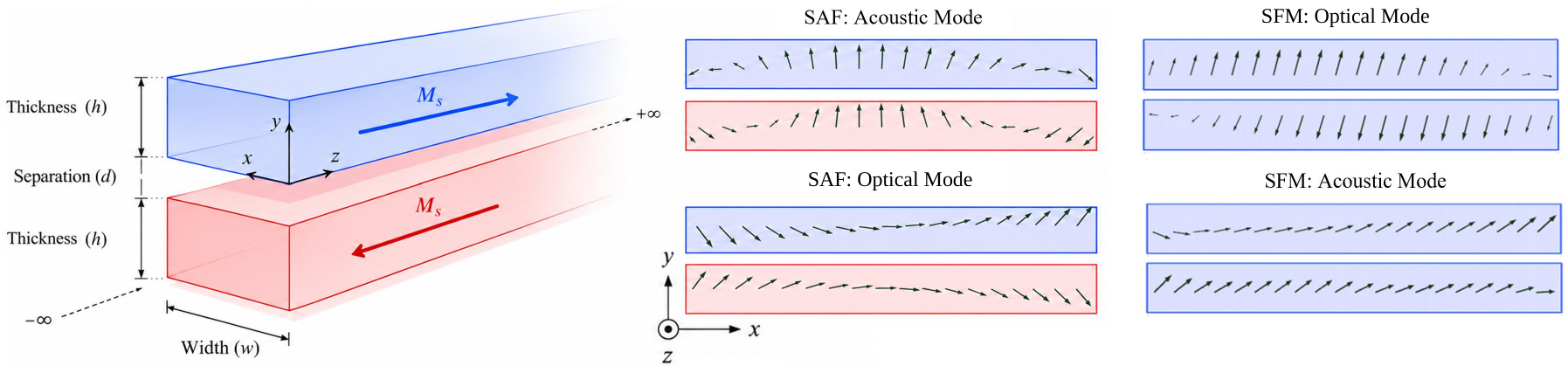}
\put(-505,110){\large (a)}
\put(-282,110){\large (b)}
\put(-133,110){\large (c)}
\end{tabular}
\caption{(a) Geometry of the SAF waveguide composed of two
identical, infinitely long magnetic stripes of width $w$ and thickness $h$, separated by a nonmagnetic spacer of thickness $d$. The equilibrium magnetizations are directed along the stripe axis $z$ and are antiparallel in the SAF configuration shown. (b) and (c) Schematic transverse dynamic magnetization profiles of the fundamental acoustic (A) and optical (O) modes in the SAF and SFM
configurations, respectively. The black arrows represent normalized transverse dynamic magnetization vectors at an arbitrary instant
of time. The stripe colors indicate the equilibrium magnetization directions: different colors denote antiparallel alignment (SAF), and the same color denotes parallel alignment (SFM).}
\label{fig: geometry}
\end{figure*}

Synthetic antiferromagnets (SAFs) consist of ferromagnetic layers separated by nonmagnetic spacers, with antiparallel magnetizations, and are key components of spintronic devices~\cite{Dui18, Full00, Hon02, Apa16}. A functional SAF requires a static coupling that stabilizes the antiparallel alignment and a dynamic coupling that hybridizes the precession of the layers into acoustic (A) and optical (O) modes. In conventional SAFs, both are provided mainly by the Ruderman--Kittel--Kasuya--Yosida (RKKY) interaction across an ultrathin metallic spacer~\cite{Gru86, Par90}, while dipolar fields and spin currents can contribute to the dynamic coupling~\cite{Sor20}. Spin waves (SWs) in coupled layers have been studied for four decades~\cite{Gru85, Mik85, Zha94a, Zha94b}, and magnonics has renewed this interest~\cite{Chu22}, mostly in RKKY-coupled SAFs, often with perpendicular magnetic anisotropy (PMA)~\cite{Hua23, Per24, Ma25}.

For magnonics, RKKY coupling is restrictive. 
It requires spacers of specific metals, such as Ru or Ir, about one nanometer thick, and its effective field decreases with the thickness of the magnetic layers, 
which favors ultrathin layers~\cite{Kuss2023}, where dipole-dominated SWs can have low group velocities~\cite{Kalinikos_1986}.
Spin-orbit interactions at interfaces with heavy metals, common in such stacks, additionally increase SW damping, although low-damping alternatives have been developed~\cite{Zha24, Per24, Ish20, Gla23}. Moreover, the spacer thickness fixes the sign of the coupling, so the remanent alignment of the layers cannot be reconfigured.

These constraints are avoided by long-range dipolar interactions, which allow thick, low-damping layers separated by dielectric spacers to be coupled. Furthermore, they dominate RKKY coupling for layers that are several tens of nanometers thick~\cite{Gal21, Gal24}. They are also the origin of the distinctive SW properties of SAFs and synthetic ferromagnets (SFMs), such as switchable nonreciprocity~\cite{Gal19, Ish20, Gla23, Jim25} and focusing~\cite{Gal21}. Nevertheless, SAFs in which the dipolar interaction provides both the static and the dynamic coupling have received much less attention. In extended films, a uniformly magnetized layer produces no static stray magnetic field,  so the films are not coupled statically and the antiparallel alignment is not stabilized. 
Furthermore, the uniform precession produces no dynamic stray field, so the A--O splitting vanishes in the long-wavelength limit.

Lateral confinement in one direction, i.e., stripe geometry, removes both limitations. First, owing to shape anisotropy, two stacked stripes can remain in either an antiparallel or a parallel (meta)stable state at zero magnetic field, and we refer to these configurations as the SAF and SFM. If the switching fields of the stripes are differentiated, e.g., through their different cross-section, length or geometry of their ends alone, a proper sequence of external magnetic fields switches the structure between the two states~\cite{Kirk1997,Gubbiotti2007Collective,Baumgaertl2021}.
Such field-controlled reconfiguration is an established route to reprogrammable magnonic media~\cite{Szulc2019PRB, 10.1021/acsnano.2c04256, Wan18,Baumgaertl2021}. Secondly, quantization across the stripe width, combined with dipolar pinning at the edges, gives every width mode a nonzero transverse wave number~\cite{Guslienko2002}, so the dynamic dipolar coupling persists even at zero wave vector along the stripe axis, $k_z=0$.

Stripes are the natural geometry of SW waveguides~\cite{Zhe22, Cen26}, the basic elements of wave-based information processing~\cite{Khi05, Wan24b}, and dipolarly coupled waveguides underlie magnonic directional couplers~\cite{Wan18, Wan20, Szu25}. 
Previous studies of layered nanowire arrays, referred to as magnonic crystals, have addressed both parallel and antiparallel magnetization configurations~\cite{Gubbiotti2018,Gubbiotti2019}. In contrast, here we focus on a single nanowire composed of two identical, dipolarly coupled nanostripes at zero applied magnetic field and zero longitudinal wave vector.
The modes at zero longitudinal wave vector are central to this question: they mark the regime in which dipolar coupling between extended films vanishes, and they are directly accessible in ferromagnetic resonance experiments.

In this work, we study a dipolarly coupled bilayer stripe that can be prepared in either the SAF or the SFM configuration, and we compare the SW dynamics in the two states of the same structure.
The system consists of two identical CoFeB stripes separated by a nonmagnetic spacer. We show that, by modifying only the geometry of the stripe ends, the system can be reproducibly switched between the SFM and SAF configurations, both of which remain stable at zero field. Furthermore, we show that the long-range dynamic dipolar interaction between the magnetic stripes gives rise to a pronounced frequency splitting between the A and O SW branches, even for comparatively thick nonmagnetic spacers and, remarkably, at zero longitudinal wave vector.
An analytical model of the dipolarly coupled bilayer, evaluated at the quantized transverse wave numbers, reproduces this splitting for thin stripes. We further determine the multimode A and O SW spectra and show how they evolve with the spacer thickness, stripe thickness, and stripe width. Comparing the SAF and SFM configurations, we find that in thick SFM stripes the A--O splitting of higher-order modes is strongly suppressed although the interstripe coupling remains finite, so that a small splitting alone does not indicate decoupled stripes. In the SAF, the nonreciprocal dipolar interaction makes the transverse mode profiles asymmetric, with a continuous phase variation across the stripe width. Finally, we analyze numerically the corresponding ferromagnetic resonance (FMR) response that is expected in standard broadband measurements. The calculated FMR spectra reveal distinct excitation and detection efficiencies of A and O modes in the two configurations. In the SAF, they also reveal antisymmetric modes, which become excitable by a uniform microwave field owing to the symmetry breaking caused by the nonreciprocal dipolar interaction. These features provide experimentally accessible signatures of the magnetic configuration and mode symmetry.
 This work extends the research of dipolarly coupled SAFs and SFMs from extended films to waveguide geometries, in which lateral confinement and dipolar interlayer coupling jointly determine both the static and dynamic properties. The results elucidate the physical mechanisms governing SW dynamics in dipolarly coupled stripes in SAF and SFM configurations and provide design principles for reconfigurable magnonic waveguides.

The paper is organized as follows. Section~\ref{sec: methods} introduces the coupled-waveguide geometry and describes the finite element calculations, analytical model, and micromagnetic simulations. Section~\ref{sec: results} presents the static magnetic configurations and switching between the SFM and SAF configurations, followed by an analysis of the SW spectra, mode profiles, and FMR response. The effects of interstripe separation, stripe thickness, and stripe width are examined to clarify the role of dynamic dipolar coupling. Additional spectra and spatial profiles, details of the switching simulations, a time-domain validation of the eigenfrequencies, and the derivation of the analytical model are given in the Supplemental Material.

\section{\label{sec: methods}{System} and methods}

The system under consideration is schematically illustrated in
Fig.~\ref{fig: geometry}(a). It consists of two identical infinitely
long CoFeB nanostripes placed parallel to each other and separated by
a nonmagnetic dielectric spacer of thickness $d$. The stripes are
oriented along the $z$ direction and have width $w$ along the $x$
direction and thickness $h$ along the $y$ direction.
The magnetization dynamics in CoFeB stripes is modeled using a saturation magnetization
$M_s=1300$~kA/m and a Gilbert damping constant $\alpha=0.01$. The
exchange stiffness is set to
$A_{\mathrm{ex}}=20~\mathrm{pJ/m}$.
These parameters are kept fixed
while the spacer thickness, stripe width, and stripe thickness are
varied.

Since the stripes are assumed to be infinitely long and
magnetically homogeneous along the $z$ direction, the problem is
solved on two-dimensional domain representing their cross section in the $xy$ plane.
In the present work, we restrict the analysis to modes
with zero longitudinal component of wave vector, $k_z=0$, i.e., without
SW propagation along the nanostripe
axis; the extension to propagating modes
with $k_z\neq0$ is left for future work. Instead, we
focus on a different fundamental problem: the dynamic dipolar coupling
induced by lateral confinement.
In an infinite bilayer, the interlayer dynamic stray field vanishes
for the uniform mode ($\mathbf{k}=0$). In a
stripe of finite width, however, lateral confinement
and dipolar pinning yield a nonzero transverse  wave
number $k_n>0$ for all width modes, including
$n=1$~\cite{Guslienko2002,Guslienko2003}. Consequently, even at $k_z=0$, the dynamic
magnetization generates a finite stray field that couples the two
stripes. 
Within this framework, we focus on the dipolar coupling mechanism and its impact on the magnetization dynamics in both coupled subsystems.

The equilibrium magnetizations are oriented along the long axes of the
stripes due to the shape anisotropy. The antiparallel configuration, with the
magnetizations of the top and bottom stripes directed along $+z$ and
$-z$, respectively, corresponds to the SAF
configuration and constitutes the main system studied in this work. For reference, we also consider the SFM
configuration, in which the equilibrium magnetizations of the two stripes are parallel and are directed along $+z$. The
corresponding SAF waveguide is shown schematically
in Fig.~\ref{fig: geometry}(a), together with fundamental
A and O dynamic
modes for SAF and SFM in  Figs.~\ref{fig: geometry}(b) and \ref{fig: geometry}(c), respectively. The arrows indicate the dynamic magnetization components in the
two CoFeB stripes at an arbitrary instant of time. 

We investigate the system using three complementary
approaches. Finite element method (FEM) calculations constitute the main
numerical tool and are used to solve the eigenvalue problem, providing
both the eigenfrequency spectrum and the spatial profiles of the SW
modes. An analytical model is employed to identify the physical mechanism
of the dipolar coupling between the two stripes and to interpret the
A--O mode splitting. Finally, time-domain micromagnetic simulations are used to
determine the static magnetic configurations and to demonstrate the
reconfigurability of the nanostripes through switching between the
 SAF and SFM configurations.
They also provide an independent validation of the calculated eigenmode
frequencies.

\subsection{\label{subsec: fem}{ Finite element  simulations }}
The magnetization dynamics are calculated using FEM, implemented in COMSOL~\cite{Szulc2025,Hyun2026}. The Landau--Lifshitz--
Gilbert equation is introduced through the Coefficient Form PDE
interface,
\begin{equation}
\frac{\partial \mathbf{M}}{\partial t}
=
-|\gamma|\mu_0\mathbf{M}\times\mathbf{H}_{\mathrm{eff}}
+
\frac{\alpha}{M_s}
\mathbf{M}\times
\frac{\partial \mathbf{M}}{\partial t},
\label{eq:LLG}
\end{equation}
where $\mathbf{M}$ is the magnetization vector, $\gamma$ is the
gyromagnetic ratio, $\mu_0$ is the vacuum permeability, 
and $\alpha$ is the Gilbert damping
constant. The effective magnetic field is written as
\begin{equation}
\mathbf{H}_{\mathrm{eff}}
=
\mathbf{H}_0
+
\frac{2A_{\mathrm{ex}}}{\mu_0 M_s^2}
\nabla^2\mathbf{M}
+
\mathbf{H}_{\mathrm{d}},
\label{eq:Heff}
\end{equation}
where $A_{\mathrm{ex}}$ is the exchange stiffness constant and $\mathbf{H}_{\mathrm{d}}$ is the demagnetizing field.
In the present study, the external magnetic field is set to zero ($\mathbf{H}_0=0$)
when investigating SW dynamics.

The demagnetizing field is calculated using the magnetic scalar
potential $\phi$, $\mathbf{H}_{\mathrm{d}}=-\nabla\phi$,
and the Gauss's law
$\nabla\cdot(\mathbf{H}_{\mathrm{d}}+\mathbf{M})=0$, which leads to 
Poisson's equation inside the magnetic domains,
\begin{equation}
\nabla^2\phi=\nabla\cdot\mathbf{M},
\label{eq:scalarpotential}
\end{equation}
which is reduced to Laplace's equation in the surrounding nonmagnetic
region $\mathbf{M}=0$.

In simulations, we impose free exchange boundary conditions at the surfaces of both CoFeB stripes,
\begin{equation}
\frac{\partial \mathbf{m}}{\partial \textbf{n}}=0,
\label{eq:exchangeBC}
\end{equation}
where $\mathbf{m}$ is a vector of dynamical components of the magnetization and $\textbf{n}$ denotes
the direction normal to the magnetic boundary. 
Any effective pinning of the dynamic magnetization
observed at the lateral stripe edges therefore originates from the
dipolar interaction rather than from an explicitly imposed pinned
boundary condition.

The 2D computational domain is a rectangle of dimensions
$(20~\mu\mathrm{m}+5w)\times(20~\mu\mathrm{m}+2h+d)$, in which the
magnetic stripes are embedded in a nonmagnetic surrounding. The domain
is discretized using triangular finite elements, with a maximum element
size of $3$~nm inside the stripes, and the Dirichlet condition $\phi=0$
is imposed on its outer boundaries.

The system of coupled equations given by Eqs.~\eqref{eq:LLG} and \eqref{eq:scalarpotential}
is linearized after the assumed static magnetization configuration. The resulting frequency eigenproblem is then solved numerically to find the frequencies of SWs
\begin{equation}
f_n^{\mathrm{eig}}
=
f_n
+
i\Gamma_n ,
\end{equation}
where $f_n$ determines the resonance frequency and
$\Gamma_n$ the half-width at half-maximum (HWHM) of the $n$-th SW eigenmode.
The related eigenvectors are dynamical components of the magnetization vector $\textbf{m}^{(n)}(\textbf{r})=[m_x^{(n)}(\textbf{r}),m_y^{(n)}(\textbf{r})]$. 
The spectral intensity corresponding to the $n$-th mode is calculated as
\begin{equation}
I_{j,n}
=
\left|
\int_{S}
m_{j}^{(n)}(\mathbf{r})\,
dS
\right|^{2},
\label{eq:intensity}
\end{equation}
where $j=x$ or $y$ and the integration extends over the cross section of both magnetic
stripes. Each eigenmode is then represented by a Lorentzian line
shape~\cite{Szulc2025,Hyun2026},
\begin{equation}
L_{j,n}(f)
=
I_{j,n}
\frac{\Gamma_n^2}
{\left[f-f_n\right]^2+\Gamma_n^2}.
\label{eq:lorentz}
\end{equation}
 The total spectral response is
calculated as
\begin{equation}
S_{j}(f)
=
\sum_n
L_{j,n}(f),
\label{eq:totalspectrum}
\end{equation}
yielding two-dimensional spectral intensity maps
$S_{j}(f)$ for the $j$th component of $\textbf{m}$. 

\subsection{ Analytical model
\label{subsec: theory}}

Analytical solutions of the linearized LLG
equations are
available only for a limited number of highly symmetric geometries, such as
extended films~\cite{Kalinikos_1986} and infinitely long cylindrical
nanowires~\cite{PhysRevB.63.134439,Rychły_2019}. For confined
nonellipsoidal structures, analytical and semianalytical treatments often
employ modal or eigenfunction expansions adapted to the sample geometry and
boundary conditions. Depending on the particular problem, the dipolar
interaction can then be treated through integro-differential  equations, perturbative approaches, or related projection
techniques. Such methods have been applied to rectangular dots~\cite{PhysRevB.72.064427}, magnetic stripes~\cite{PhysRevB.87.064424},
disks~\cite{10.1063/1.1772868,Bunyaev2015}, rings~\cite{PhysRevB.96.024446,PhysRevB.104.214402}, triangles~\cite{PhysRevB.100.184416}, and films subject to spatially nonuniform
magnetic fields~\cite{PhysRevB.93.214436}.

For the present geometry, we adopt a simpler bilayer-based description, assuming uniform dynamic magnetization components ($m_{1x}$, $m_{1y}$, $m_{2x}$, and $m_{2y}$, where the subscript numbers indicate the stripe number) across the thickness of each stripe and neglecting damping.
The natural reference system is formed by two parallel infinite
ferromagnetic layers with in-plane equilibrium magnetization. The
corresponding dipole-coupled bilayer has been extensively studied for
parallel, antiparallel, and noncollinear magnetic configurations~\cite{PhysRevB.49.339,Ish20,10.1063/10.0038642}. In
Sec.~\ref{sec:sm-bilayer-model} of the Supplemental Material, we derive
the infinite-bilayer spin-wave dispersion as a function of the continuous
transverse wave number $\mathbf{k}=k_x \hat{\mathbf{x}}$.

The finite width of the actual nanostripes is then incorporated by replacing
the continuous transverse wave number by discrete effective values $k_n$.
These values are extracted from the transverse eigenmode profiles calculated
in COMSOL for the coupled two-stripe structure and therefore implicitly
include the modification of the transverse confinement caused by the
neighboring stripe. The analytical mode frequencies are obtained by
evaluating the corresponding bilayer dispersion at $k_x=k_n$.
We refer to this construction as the mode-by-mode bilayer
approximation: each confined transverse mode is represented by its effective
wave number $k_n$, and coupling between different transverse mode orders is
not included explicitly.

For the SFM configuration, the bilayer dispersion is reciprocal,
$\omega(k_x)=\omega(-k_x)$, so the counterpropagating $+k_x$ and $-k_x$
components have the same frequency and can combine into standing modes across
the waveguide width. In the SAF configuration, the transverse dispersion is
nonreciprocal, $\omega(k_x)\neq\omega(-k_x)$. Consequently, the $+k_x$ and
$-k_x$ components of a given branch generally have different frequencies and
cannot form a pure standing wave across the stripe width.
The actual confined SAF eigenmodes therefore need not have purely sine- or
cosine-like transverse profiles.
The full infinite-bilayer solution, including the odd-in-$k_x$
part of the interlayer dipolar interaction, is derived in
Sec.~\ref{sec:sm-bilayer-model} of the Supplemental Material.
For the confined SAF modes, we additionally consider a symmetrized
standing-wave approximation in which this odd, nonreciprocal contribution
is neglected while the even dipolar coupling is retained.

Let us first consider the SFM configuration. We use as a reference system
two infinite ferromagnetic layers separated by a nonmagnetic spacer. For
transverse SWs, with $\mathbf{k}=k_x \hat{\mathbf{x}}$, the SFM bilayer is reciprocal,
so that waves with $+k_x$ and $-k_x$ have the same frequency.
For a width-quantized mode of the waveguide, characterized by
$k_x=k_n$, we define two restoring fields associated with the orthogonal
dynamic magnetization components $m_x$ and $m_y$:
\begin{equation}
H_{x,n}=M_s\left[Dk_n^2+1-F_n\right],
\qquad
H_{y,n}=M_s\left[Dk_n^2+F_n\right].
\label{eq:rest_fields}
\end{equation}
The subscripts $x$ and $y$ refer to the dynamic magnetization
components and not to the two stripes. The dipolar factors are
\begin{equation}
F_n=\frac{1-\exp(-k_n h)}{k_n h},
\;\;
C_n=
2\frac{\sinh^2(k_n h/2)}{k_n h}
\exp[-k_n(h+d)].
\end{equation}
Here, $D=2A_\text{ex}/(\mu_0M_s^2)$ is the squared exchange length.
We further introduce the field-like interlayer dipolar
coupling
\begin{equation}
G_{c,n}=M_s C_n .
\end{equation}

The A and O modes are defined by the relative
phase of the physical out-of-plane dynamic magnetization components:
$m_{2y}=m_{1y}$ for the A mode and $m_{2y}=-m_{1y}$ for the
O mode. These labels characterize the mode symmetry and do not,
in general, imply a particular frequency ordering.

Since the SFM bilayer is reciprocal, the $+k_n$ and $-k_n$ solutions of
a given branch can be combined into a time-harmonic standing mode. As shown in Sec.~\ref{sec:sm-bilayer-model} of the
Supplemental Material, transverse quantization changes the allowed wave
numbers but does not change the functional form of the infinite-bilayer
dispersion. The corresponding mode frequencies
 are therefore obtained by evaluating the bilayer
dispersion at $k_x=k_n$:
\begin{equation}
\begin{aligned}
f_{n,\mathrm{A/O}}^{\mathrm{SFM}}
&=
{\nu}
\Bigg[
{H_{x,n}}{H_{y,n}}-2G_{c,n}^{\,2}
\\
&\qquad\pm
G_{c,n}
\sqrt{
({H_{x,n}}-{H_{y,n}})^2+4G_{c,n}^{\,2}
}
\Bigg]^{1/2},
\end{aligned}
\label{eq:FM_modes}
\end{equation}
where the upper sign corresponds to the A mode and the lower sign
to the O mode.
We also define the frequency conversion factor
$\nu=|\gamma|\mu_0/(2\pi)$, so that a field-like quantity $X$ corresponds
to the ordinary frequency $f=\nu X$.

The SAF configuration is qualitatively different. For an infinite
bilayer with antiparallel equilibrium magnetizations, the transverse
SW dispersion is nonreciprocal~\cite{PhysRevB.49.339,10.1063/10.0038642}. In addition to the even
interlayer coupling $G_c=M_sC$, the exact bilayer solution contains the
odd contribution
\begin{equation}
G_s(k)=\eta G_c(k),
\qquad
\eta\equiv {\rm sign}(k),
\end{equation}
which changes sign upon reversal of the transverse wave vector.

Evaluating the nonreciprocal SAF bilayer dispersion at
$k=\eta k_n$ gives
\begin{equation}
f_{n,\mathrm{A/O}}^{\mathrm{SAF}}
=
{\nu}
\left[
\mp \eta G_{c,n}
\!+\!
\sqrt{
\left({H_{x,n}}\mp G_{c,n}\right)
\left({H_{y,n}}\mp G_{c,n}\right)
}
\right],
\label{eq:AFMpmk_discrete}
\end{equation}
where the upper signs correspond to the A mode and the lower
signs to the O mode, while $\eta=+1$ and $\eta=-1$ identify the $+k_n$ and $-k_n$ solutions, respectively.
For the confined SAF modes considered here, we use the symmetrized
standing-wave approximation
\begin{equation}
 f_{n,\mathrm{A/O}}^{\mathrm{SAF,sym}}
 =
 {\nu}
 \sqrt{
 ({H_{x,n}}\mp G_{c,n})
 ({H_{y,n}}\mp G_{c,n})
 },
 \label{eq:AFMsym}
\end{equation}
where the upper choice of the $\mp$ signs corresponds to the A mode
and the lower choice to the O mode.
In Eq.~\eqref{eq:AFMsym}, the odd, nonreciprocal contribution $G_{s,n}$ is neglected while
the even interlayer coupling $G_{c,n}$ is retained. This restores the
degeneracy of the $+k_n$ and $-k_n$ components and allows them to form
standing modes. The approximation neglects the symmetry mixing
associated with the nonreciprocal dipolar interaction and is therefore
expected to be most accurate when such mode mixing is weak. The corresponding standing-mode frequencies and further details of this
approximation are given in Sec.~\ref{sec:sm-bilayer-model} of the
Supplemental Material.

\subsection{\label{subsec: micromagnetics} Micromagnetic simulations}

Simulations of the static magnetic configurations discussed in
Sec.~\ref{subsec: static-switching} are performed using the finite-difference
micromagnetic package MuMax+ (version 1.2.1) with custom Python scripts~\cite{moreels2026mumax+}.
The calculations consist of relaxing two coupled magnetic layers separated by a 30-nm-thick nonmagnetic spacer.
The bottom layer is a rectangular cuboid of dimensions
$200\times20\times4000~\mathrm{nm}^3$ along the $x$, $y$, and $z$ axes, respectively. The top layer has the same thickness, width, and volume but has modified stripe-ends.
The cell discretization used is $10 \times  5 \times  20 ~\mathrm{nm}^3$. Initially, both layers' magnetizations are set to be uniform in the $z$ direction. A field $B_z=100$~mT is applied along $z$ direction and then system is relaxed via damping-only LLG equation. 
Next, two field sweeps are performed starting from this initial state: a coarse sweep with a field step of $\Delta B_z=5$~mT to identify the approximate switching fields, followed by a detailed sweep with $\Delta B_z=0.25$~mT near the switching fields and $\Delta B_z=5$~mT elsewhere.
These sweeps result in complete hysteresis loops and precisely determine the switching fields.

\begin{figure}[bp!]
\centering
\includegraphics[width=0.9\columnwidth]{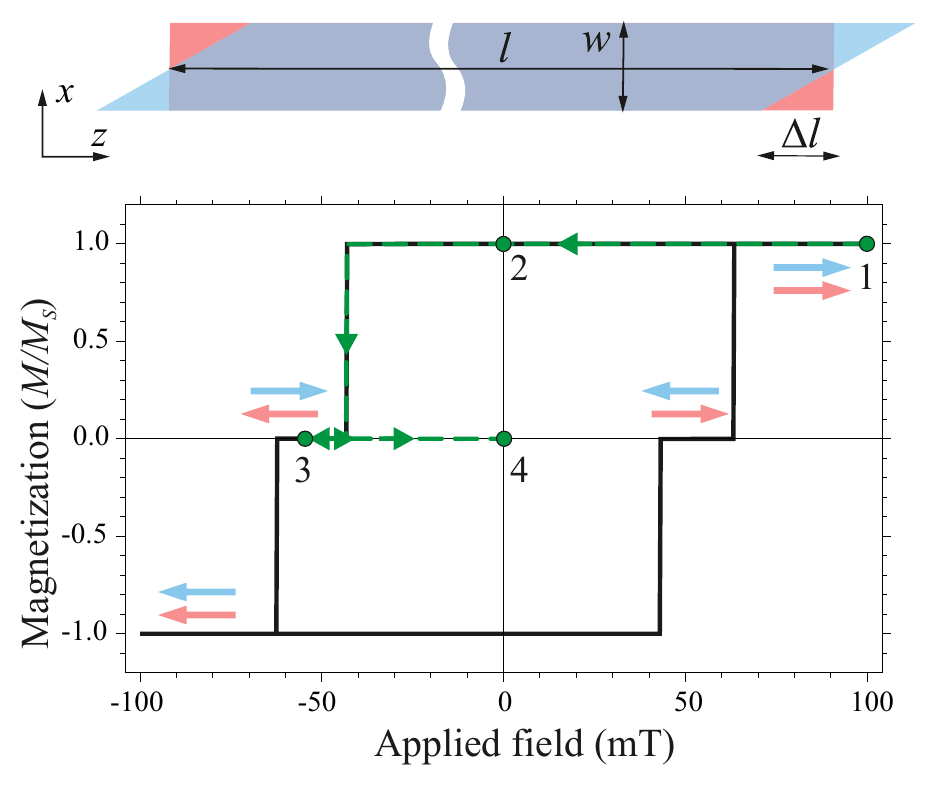}
\caption{
Micromagnetic hysteresis loop for a pair of ferromagnetic
stripes with the magnetic field applied along their long
axes. The different end geometries of the upper (blue)
and lower (red) stripes result in different
switching fields, producing an
approximately \(20\,\mathrm{mT}\)-wide plateau
corresponding to the SAF configuration.
The green dashed line indicates the switching protocol
between the SFM and SAF states. The stripe dimensions
are \(l=4000~\mathrm{nm}\), \(w=200~\mathrm{nm}\), and
\(h=20\,\mathrm{nm}\), with a separation
\(d=30~\mathrm{nm}\); the oblique cut of the upper
stripe extends over \(2\Delta l=400~\mathrm{nm}\)
-- see the inset above the hysteresis, showing
schematically the top view of the structure.
}
\label{fig:hyster}
\end{figure}

In addition to these static calculations, time-domain micromagnetic
simulations are used to provide an independent validation of the FEM
eigenfrequencies. The comparison and simulation details are given in
Sec.~\ref{sec:sm-fem-mumax-validation} of the Supplemental Material.

\section{\label{sec: results} Results}

\begin{figure*}[htp!]
\centering
\begin{tabular}{cc}
\includegraphics[page=1,width=0.4\textwidth]{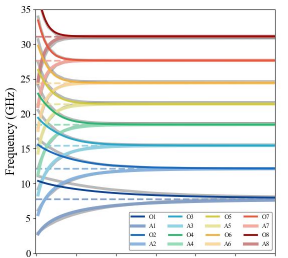}
\put(-205,182){\large (a)}
&
\includegraphics[page=1,width=0.4\textwidth]{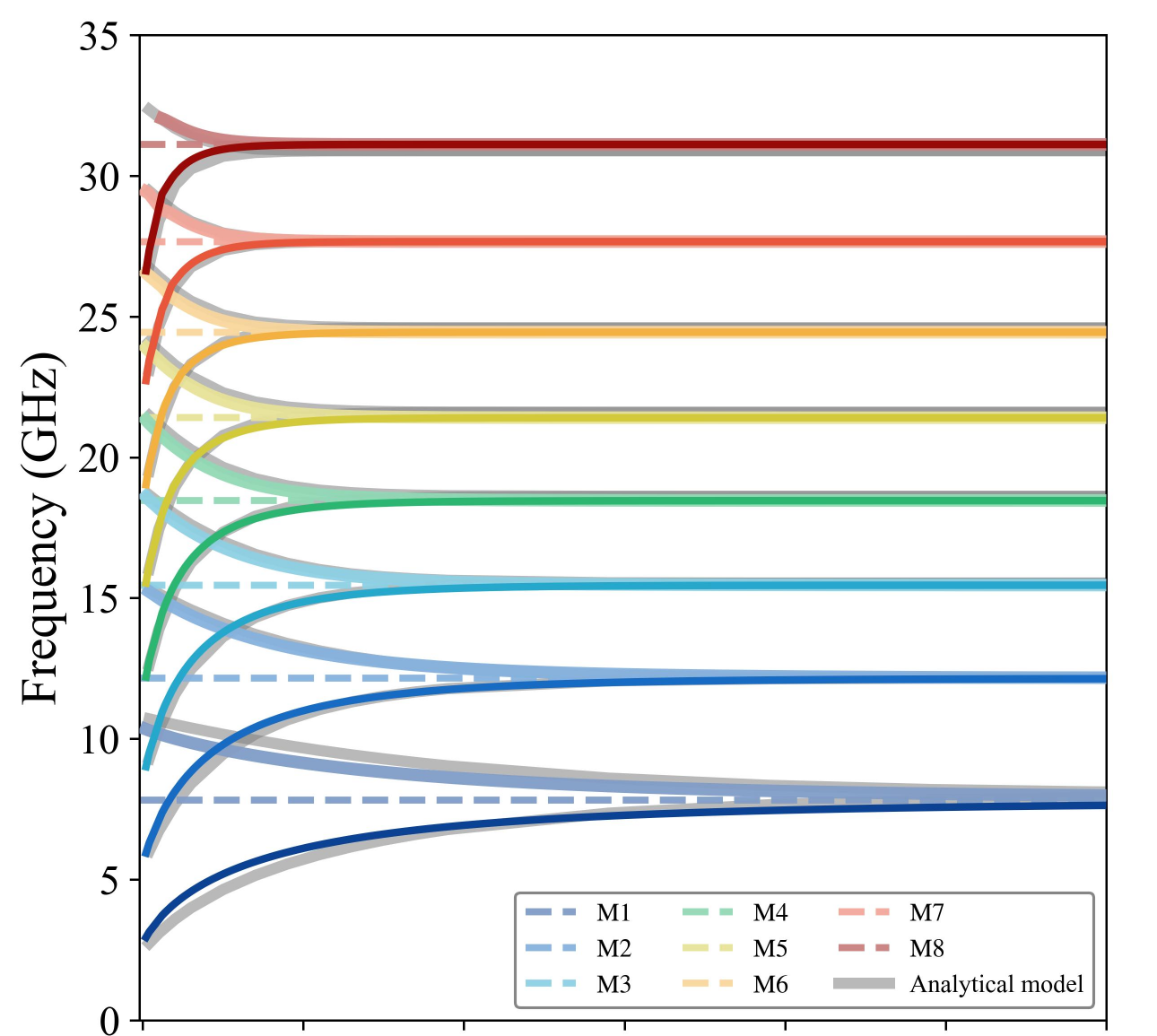} 
\put(-205,182){\large (b)}
\\
\includegraphics[page=1,width=0.405\textwidth]{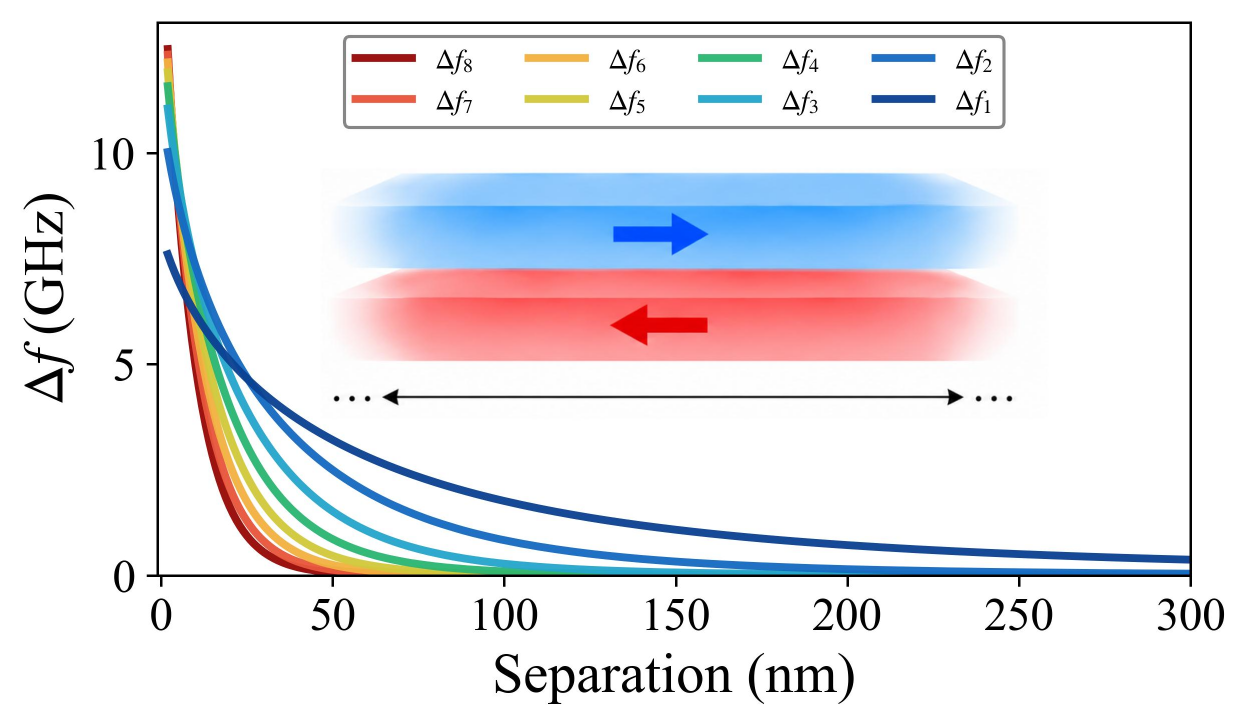}
\put(-205,112){\large (c)}
&
\includegraphics[page=1,width=0.405\textwidth]{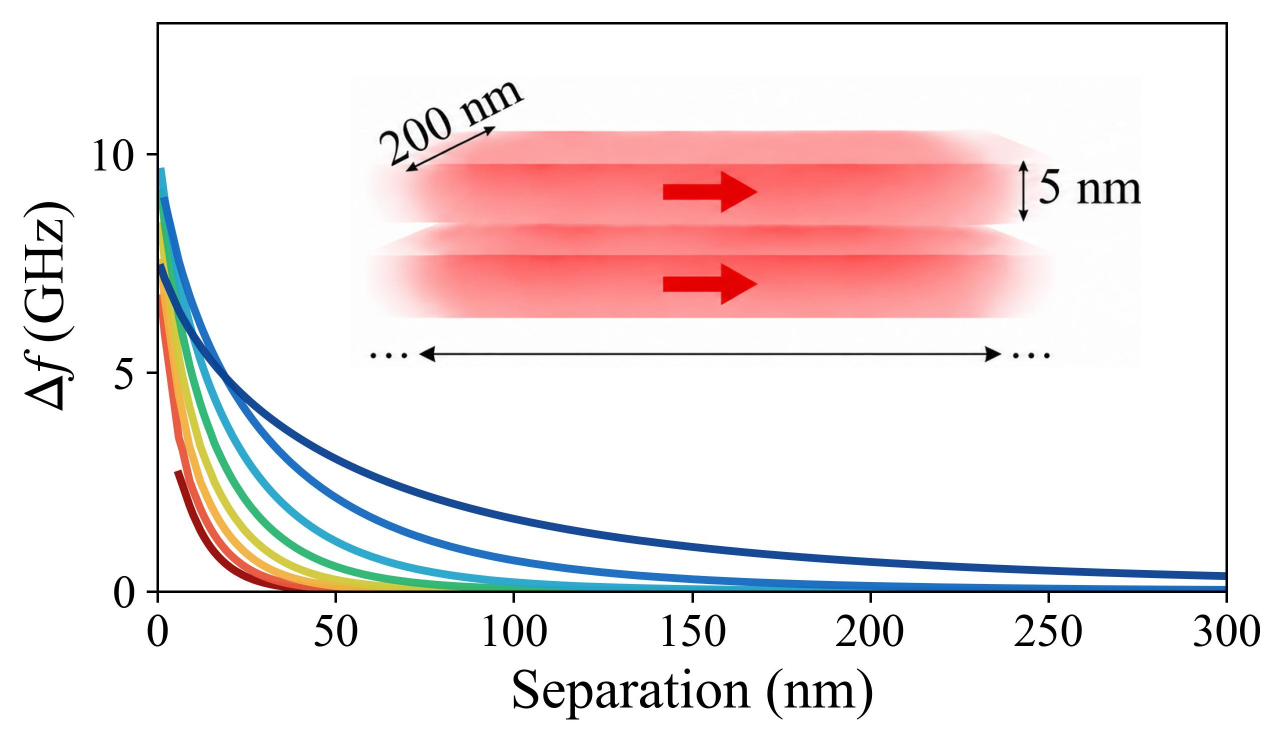} 
\put(-205,112){\large (d)}
\end{tabular}
\caption{
(a) and (b) Calculated SW eigenfrequencies as a function of the separation $d$ between the two CoFeB stripes for the SAF and SFM configurations, respectively. The A and O modes of the same order are represented by the same base color with different shades. The dashed lines (M1--M8) indicate the eigenfrequencies of the corresponding modes in an isolated  CoFeB stripe, and the gray curves show the frequencies calculated using the analytical model. (c) and (d) Corresponding frequency splitting $\Delta f_n = |f_{n, \mathrm{A}}-f_{n, \mathrm{O}}|$ between modes of the same order as a function of
$d$ for the SAF and SFM configurations, respectively. The insets show schematics of the two configurations. The calculations are performed for CoFeB stripes with a cross section of $200\times5~\mathrm{nm}^2$.
}
\label{fig: spectra-separation-5nm}
\end{figure*}

In order to investigate the dynamic coupling between the stripes, we first demonstrate switching between SFM and SAF states by changing the magnitude of the external magnetic field. Next, we study the dynamics of 5-nm-thick stripes in SAF and SFM configurations, where the assumption of uniform magnetization dynamics made in the analytical model is largely fulfilled.  Next, we analyze the geometrical parameters, thickness and width. Finally, we present the expected FMR spectra for the two magnetization configurations considered, for two orthogonal polarizations of the microwave magnetic field used for excitation.

\subsection{\label{subsec: static-switching}
Static magnetic configurations\\
and switching between SFM and SAF states}

An important issue for the dipolarly coupled ferromagnetic
stripes considered here is the preparation of the antiparallel
SAF configuration. Owing to the strong shape anisotropy,
the equilibrium magnetization of each stripe is oriented
along its long axis. For two identical stripes, however,
the switching fields are the same, and an
external field applied along the stripes switches them at
the same field. Consequently, while the SAF-to-SFM
transition is straightforward, the reverse SFM-to-SAF
transition cannot be achieved in a symmetric structure,
since both stripes reverse simultaneously.

The switching fields could be differentiated
by changing the stripe cross sections or magnetic parameters,
but this would also break the symmetry of
the system. Instead, we can
modify only the end geometry of one stripe
~\cite{Kirk1997}, which has little influence on the
overall shape anisotropy of sufficiently long stripes but
strongly affects magnetization reversal. As discussed
previously for finite ferromagnetic
stripes~\cite{Kirk1997,Szulc2019PRB}, reversal proceeds
through nucleation of a magnetic texture near the stripe
end, followed by its propagation along the stripe --
see also
Sec.~\ref{sec:sm-switching} of the Supplemental Material.

Using micromagnetic simulations, we found that modifying
the ends of the top stripe so that its
in-plane footprint is a parallelogram rather than a rectangle,
with the upper and lower long edges displaced by 400~nm
along the stripe axis while remaining separated by a
constant width of $w$, results in
switching fields of approximately
$-43$ and $-62$~mT on the descending-field branch,
differing by about $19$~mT, and provides a simple
protocol for preparing either magnetic configuration
at zero field. Starting from the saturated SFM state
(label 1 in Fig.~\ref{fig:hyster}),
the field can be reduced to zero while preserving the SFM
configuration (label 2).
Upon reversing the field, the bottom stripe,
with perpendicular ends, switches first at approximately
$-43$~mT, whereas the top stripe, with oblique ends,
does not switch until approximately $-62$~mT. Thus,
the first switching event brings the system into the SAF
state (label 3).
The field can then be returned to zero while the SAF
configuration remains stabilized by the shape anisotropy
(label 4).
Thus, an appropriate sequence of longitudinal magnetic
fields allows both the SFM and SAF configurations to be
reproducibly prepared at zero applied field.

\subsection{\label{subsec: saf-separation-5nm} Spin waves in 5-nm-thick SAF -- dependence on the separation}

\begin{figure*}[htp!]
\centering
\begin{tabular}{c}
\includegraphics[page=1,width=0.99\textwidth]{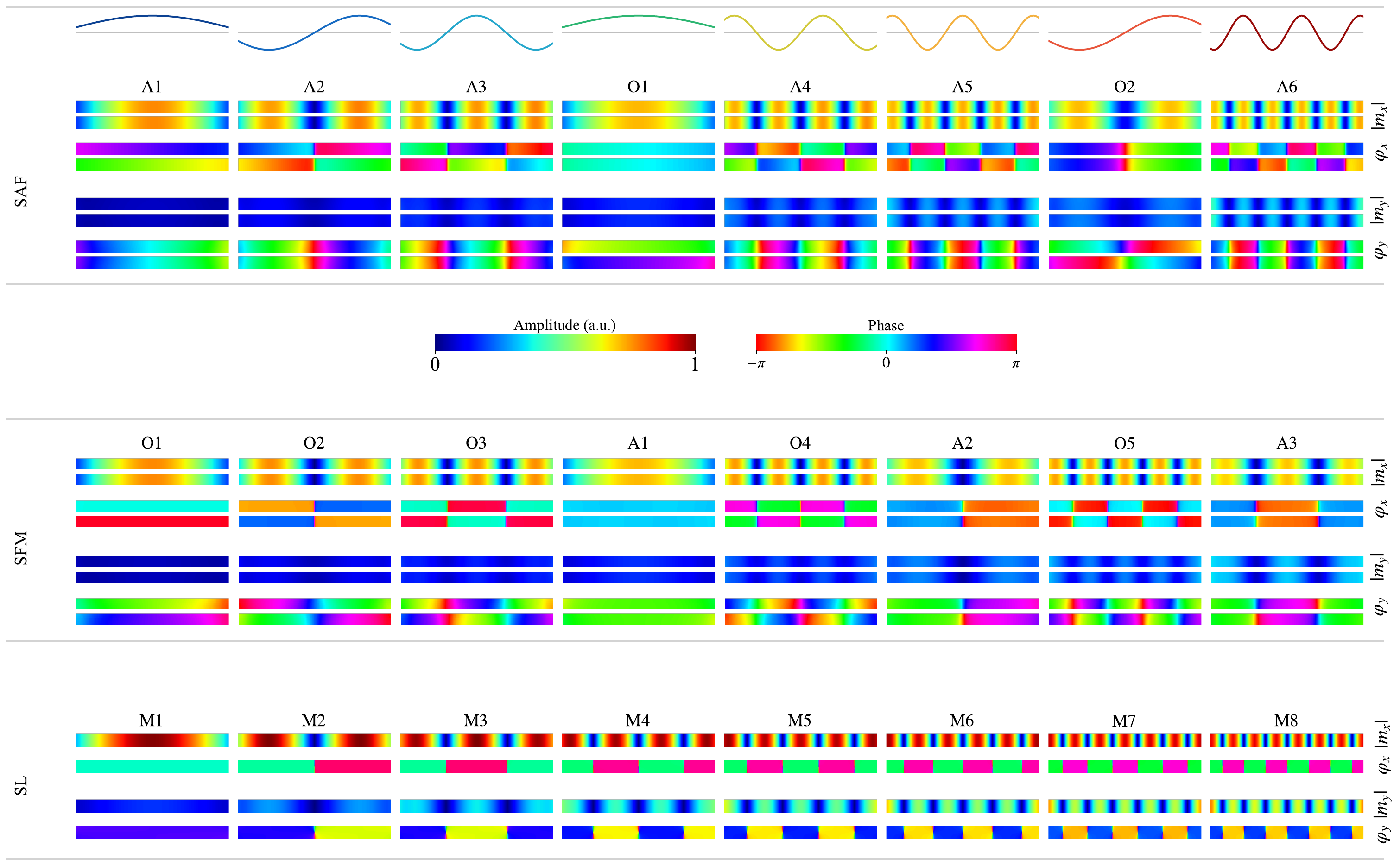} 
\put(-505,317){\large (a) }
\put(-440,317){$200 \times 5\,\mathrm{nm}^2$}
\put(-487,313){\includegraphics[width=0.08\textwidth]{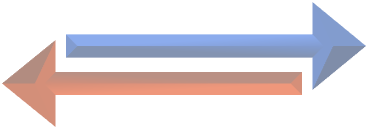}}
\put(-505,167){\large (b) }
\put(-485,163){\includegraphics[width=0.08\textwidth]
{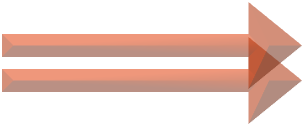}}
\put(-505,64){\large (c) }
\put(-485,60){\includegraphics[width=0.08\textwidth]
{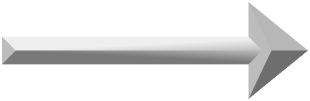}}
\end{tabular}
\caption{
Dynamic magnetization profiles of the eight
lowest-frequency SW modes, ordered by increasing frequency, for a spacer thickness of $d=2~\mathrm{nm}$ in the (a)
 SAF and (b) SFM configurations. (c) Corresponding profiles in an isolated CoFeB stripe are shown for comparison. For each mode, the rows show, from top to bottom, the amplitude $|m_x|$ and phase $\varphi_x$ of the $x$ component and the amplitude $|m_y|$ and phase $\varphi_y$ of the $y$ component of the
dynamic magnetization. The curves above the maps in (a) show the sinusoidal profiles with the quantized wave numbers
$k_n = n\pi/w_{\mathrm{eff},n}$ used in the analytical model, which assumes a uniform dynamic magnetization across the stripe thickness; the effective width $w_{\mathrm{eff},n}$ accounts for dipolar pinning at the
stripe edges. The color scales show the normalized
 amplitude and phase. The arrows next to the panel labels indicate the static magnetization directions in the stripes. Each stripe has a cross section of $200\times5~\mathrm{nm}^2$.
}
\label{fig: mode-profiles-5nm}
\end{figure*}

We begin our study of SW dynamics by analyzing 
the SW modes of a pair of vertically stacked, infinite CoFeB stripes, each 200~nm wide and 5~nm thick, with magnetization oriented along the $+z$ and $-z$ axes in the top and bottom stripes, respectively (i.e. with SAF configuration), as a function of the separation $d$ between them. The results of FEM computations are shown in Fig.~\ref{fig: spectra-separation-5nm}(a). 
At large separations ($d>300$~nm), the mode pairs (marked with different shades of the same color) are nearly degenerate and approach the SW frequencies of an isolated CoFeB stripe, i.e., at 7.8, 12.1, 15.5, 18.5, 21.4, 24.4, 27.7 and 31.1~GHz.
The isolated-stripe frequencies are marked by dashed horizontal lines in Fig.~\ref{fig: spectra-separation-5nm}(a). 

As the separation decreases, the frequency splitting $\Delta f_n$ between the A and O modes of the same order $n$ increases. 
The dependence of $\Delta f_n$ on $d$ is shown in Fig.~\ref{fig: spectra-separation-5nm}(c). 
At large separations, higher-order mode pairs have smaller splittings than lower-order pairs, but this ordering changes as $d$ decreases to approximately $20$~nm and below; see Fig.~\ref{fig: spectra-separation-5nm}(c). 
For instance, at $d<8$~nm, $\Delta f_1$ is the smallest splitting among the eight mode pairs shown. 
This observation shows that the dynamic interaction between the stripes depends on both the SW mode profile and the separation, even though the interstripe coupling is purely magnetostatic. 
This behavior is  analyzed in detail in the following sections. First, we identify the SW modes observed in the spectra.

\subsubsection{\label{sssec: saf-mode-analysis-5nm} Spin waves in SAF -- mode analysis}

The cross-sectional profiles of the SWs in an isolated stripe are shown in Fig.~\ref{fig: mode-profiles-5nm}(c). These are standing SWs with frequencies that increase with mode quantization across the stripe width. Although the assumed configuration is of the Damon--Eshbach type (the wave numbers are perpendicular to the in-plane magnetization)~\cite{DAMON1961}, the nonreciprocal amplitude distribution across the thickness is not visible due to the small thickness. The inversion symmetry of the stripe also ensures a reciprocal dispersion relation, so waves propagating in opposite directions at the same frequency have equal magnitudes of their wavenumbers and can form standing modes. 
Although free boundary conditions, Eq.~\eqref{eq:exchangeBC}, are imposed at all surfaces of the nanostripe in the simulations, the low-order modes exhibit pinned magnetization at the lateral edges of the stripe [see modes M1 and M2 in Fig.~\ref{fig: mode-profiles-5nm}(c)]. This is an effect of the dynamic dipolar  interactions resulting in  pinning of the magnetization~\cite{Guslienko2002,Guslienko2003}. Importantly, the pinning strength decreases with increasing mode number and becomes weak for higher-order SWs; see, for instance, the profiles of modes M5--M8. 

Because the equilibrium magnetizations are antiparallel in SAF, the two stripes precess in opposite senses, so, in-phase oscillations of $m_x$ between the stripes are accompanied by out-of-phase oscillations of $m_y$, and vice versa.
Following the definition in Ref.~\onlinecite{Gla23}, the A and O modes are distinguished by in-phase and out-of-phase oscillations of the out-of-plane component $m_y$, respectively [Fig.~\ref{fig: geometry}(b)].
These phase relations are reproduced by the numerical profiles for $h=5$~nm and $d=2$~nm in Fig.~\ref{fig: mode-profiles-5nm}(a). 
The SW amplitude distribution of these modes is very similar to those of the single stripe, justifying the use of the model presented in Sec.~\ref{subsec: theory}, in which we assume harmonic solutions along the $x$ axis [see the line profiles at the top of Fig.~\ref{fig: mode-profiles-5nm}(a)]. 
The mode profiles obtained from FEM simulations are used to determine the quantized wave vectors $k_n$ for analytical calculations 
(Sec.~\ref{subsec: theory}).
It is done using the effective width $w_{{\rm eff},n}=n\pi/k_n$~\cite{Guslienko2002}, which is estimated by fitting the numerical profile for $n=1$ and linearly interpolating to the mode considered unpinned (here $n=8$, for which $w_{{\rm eff},n}\approx w\; 4.5/4$).

The model also very accurately reproduces the mode frequencies in the SAF as a function of separation [see the gray lines in Fig.~\ref{fig: spectra-separation-5nm}(a)]. 
This agreement indicates that neglecting coupling between different mode orders, nonreciprocity, and amplitude variations across the thickness has a limited effect on the calculated frequencies in this regime.

As discussed above, as the separation between the stripes decreases, the coupling between the stripes and the frequency splitting between the A and the O modes increase. Thus, we can expect some changes to the SW profiles resulting from the magnetostatic dynamical coupling between the stripes. Although the small stripe thickness of $h=5$~nm favors an approximately uniform SW amplitude across the thickness, some changes can still be observed along the stripe width. In particular,  the SW profiles of the SAF exhibit two features that distinguish them from SW modes in the isolated stripe [see Figs.~\ref{fig: mode-profiles-5nm}(a) and \ref{fig: mode-profiles-5nm}(c)]:
(i) The amplitude distribution is asymmetric in the $x$ direction, especially for higher-order modes. For example, for A5 and A6, the amplitude of the $m_x$ component is stronger at the right edge of the stripe than at the left. 
(ii) The phase of the dynamical magnetization components changes continuously along the width of the stripes, with the direction of the phase change being opposite for A and O modes (especially clearly visible for  A1 and O1). 
This property is less pronounced at large separations between the stripes and becomes more significant for thicker stripes, as shown in the following sections. 

\begin{figure*}[t!]
\centering
\begingroup
\setlength{\unitlength}{\textwidth}
\begin{picture}(1,0.393)
\put(0,0){\includegraphics[page=1,width=0.610\textwidth,height=0.370\textwidth]{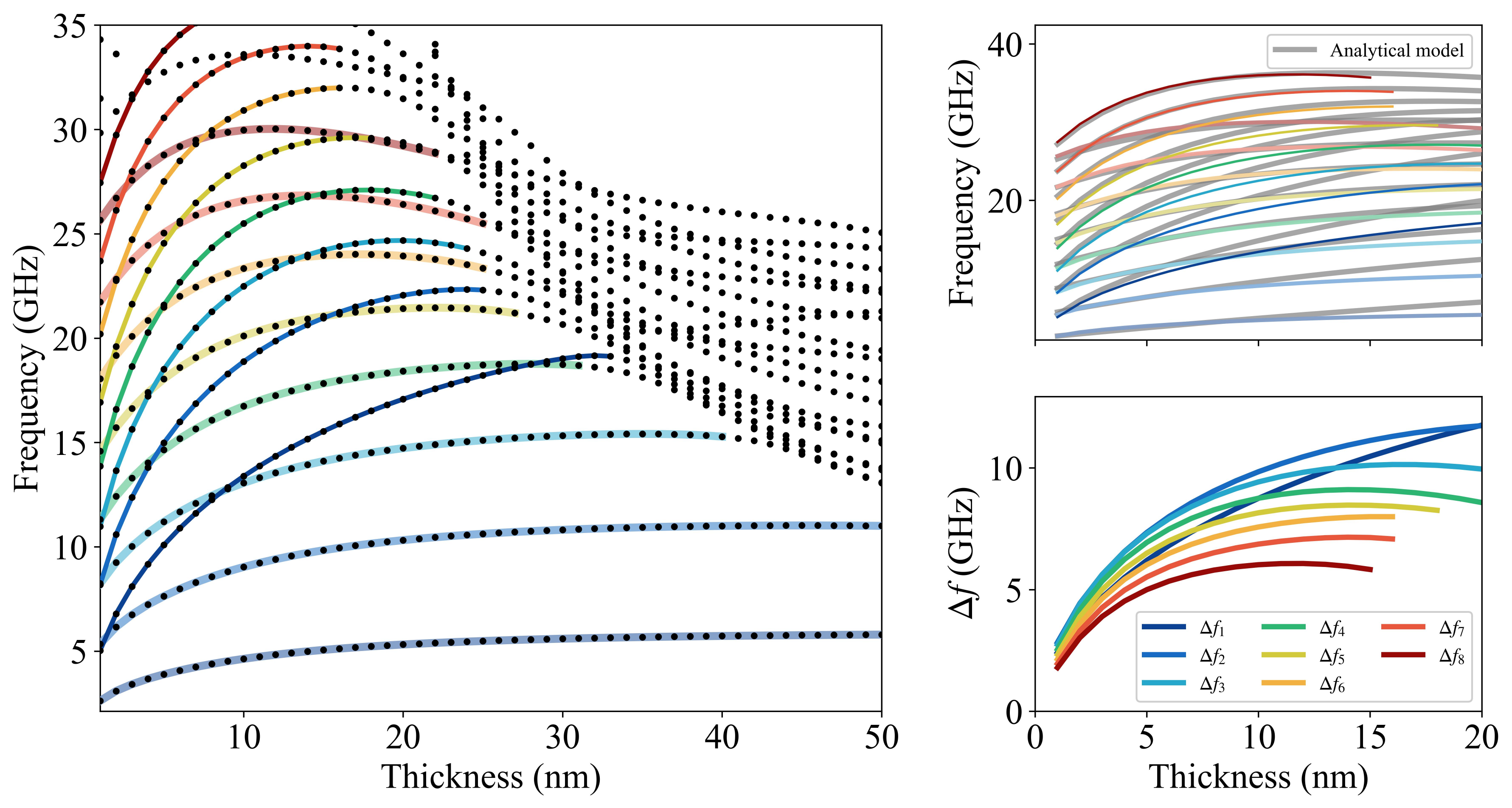}}
\put(0.630,0.003){\includegraphics[page=1,width=0.370\textwidth,height=0.364\textwidth]{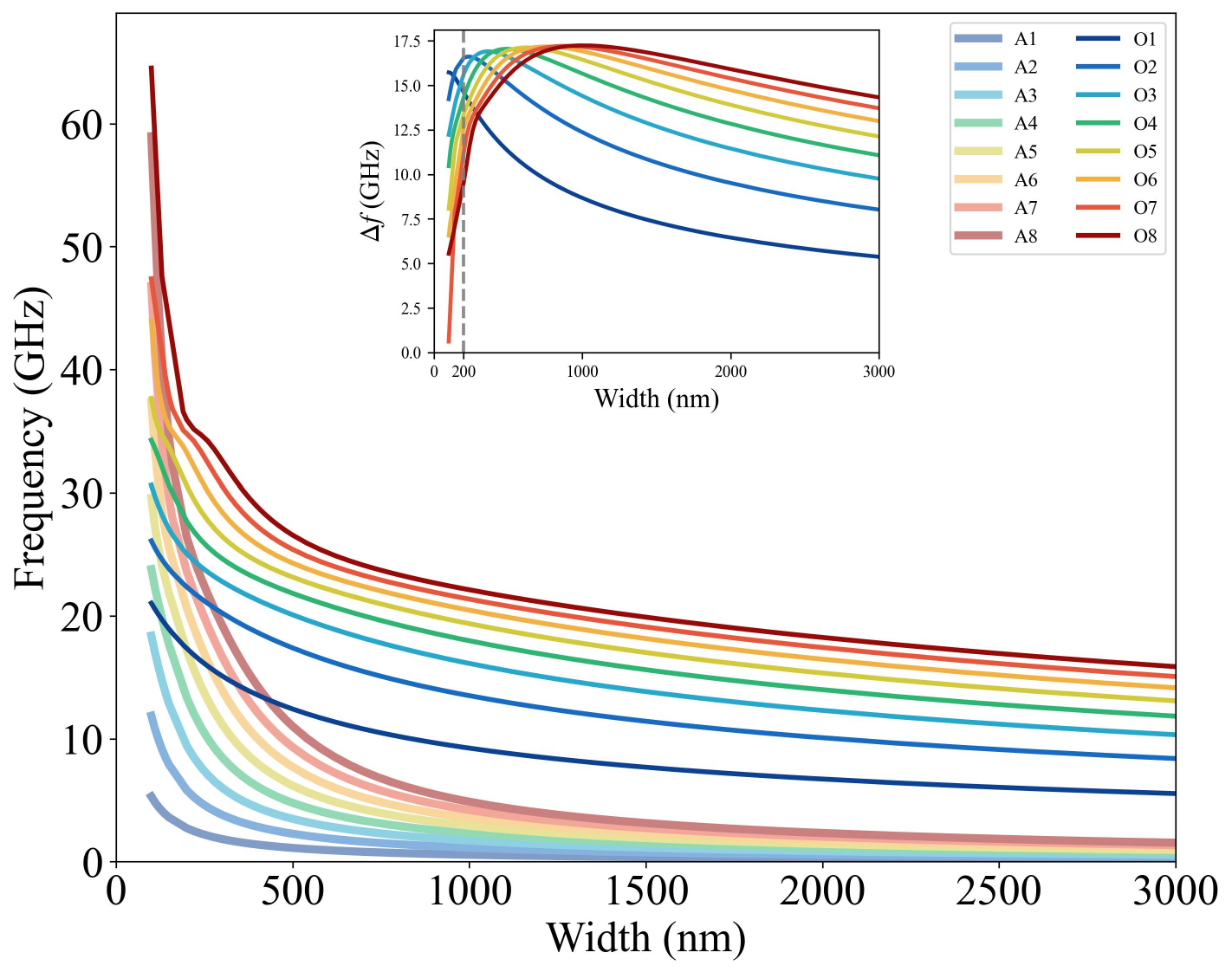}}
\put(0.008,0.374){{\large (a)}}
\put(0.035,0.364){\includegraphics[width=0.08\textwidth]{Pic/icon_AFM.png}}
\put(0.119,0.374){{$200\times h~\mathrm{nm}^2$}}
\put(0.390,0.374){{\large (b)}}
\put(0.419,0.364){\includegraphics[width=0.08\textwidth]{Pic/icon_AFM.png}}
\put(0.503,0.374){{$200\times h~\mathrm{nm}^2$}}
\put(0.390,0.190){{\large (c)}}
\put(0.635,0.374){{\large (d)}}
\put(0.664,0.364){\includegraphics[width=0.08\textwidth]{Pic/icon_AFM.png}}
\put(0.748,0.374){{$w\times20~\mathrm{nm}^2$}}
\end{picture}
\endgroup
\caption[Geometrical tuning of the SAF SW spectrum]{{Geometrical tuning of the SAF SW spectrum. (a) SW eigenfrequencies as a function of stripe thickness $h$ at $w=200$~nm and $d=10$~nm. Colored curves identify the selected A and O mode pairs, while black dots show the COMSOL eigenfrequencies. (b) Comparison with the analytical model for $h\leq20$~nm. (c) Corresponding A--O splitting, $\Delta f_n=|f_{n,\mathrm{A}}-f_{n,\mathrm{O}}|$, as a function of $h$. (d) SW eigenfrequencies as a function of stripe width $w$ at $h=20$~nm and $d=2$~nm; the inset shows the corresponding A--O splittings. Eight A and eight O modes are displayed.}
 }
\label{fig: spectra-thickness}
\label{fig: spectra-width}
\end{figure*}

The continuous phase change observed in Fig.~\ref{fig: mode-profiles-5nm}(a) along the stripe width can be explained by nonreciprocity in SW propagation between the $+x$ and $-x$ directions. Indeed, the SW dispersion relation in the Damon--Eshbach configuration is asymmetric in bilayers formed by magnetostatically coupled ferromagnetic films with opposite magnetization~\cite{Gal19,Ish20}. In the case of a finite width, the SW pattern is formed by waves propagating in opposite directions, which have  different wavelengths. Therefore, their superposition forms a flowing wave with continuous variation in the phase front rather than a standing wave with fixed nodal points~\cite{Zingsem2019}.
We note that the analytical model involved in the previous section neglects the asymmetry of the SW amplitude distribution, but recovers the splitting between A and O modes very well. 

Before conducting a more in-depth analysis of dipolar interactions in the SAF, let us examine SWs in the same system, but with the magnetization oriented parallel in both stripes, i.e., a synthetic ferromagnet (SFM). 

\subsection{\label{subsec: sfm-separation-5nm} Spin waves in SFM -- dependence on separation, 5~nm thickness}

Figure~\ref{fig: spectra-separation-5nm}(b) shows the dependence of SW frequency on the separation $d$ in SFM composed of two stripes with a $200\times5~\mathrm{nm}^2$ cross section. This dependence is qualitatively similar to that for SAF shown in Fig.~\ref{fig: spectra-separation-5nm}(a). Clearly, at large $d$, the frequencies of SFM and SAF approach the same isolated-stripe limits. However, there are some differences. In particular, the low-frequency mode of each pair of modes of the same order is now the O mode and the high-frequency mode is the A mode [see a schematic representation in Fig.~\ref{fig: geometry}(c) and the profiles of SWs in Fig.~\ref{fig: mode-profiles-5nm}(b)]. The O (A) mode frequency in SFM decreases (increases) more slowly than the A (O) mode frequency in SAF as $d$ decreases. 
The weaker separation dependence of the SFM branches results in narrower A--O frequency splittings than in SAF, especially at small $d$ [compare Figs.~\ref{fig: spectra-separation-5nm}(c) and \ref{fig: spectra-separation-5nm}(d)]. The difference in {$\Delta f_n\equiv|f_{n,\mathrm{A}}-f_{n,\mathrm{O}}|$} is more pronounced for higher-order modes. For instance, at $d=1$~nm, $\Delta f_3$ is approximately $11.78$~GHz in SAF and $9.60$~GHz in SFM (the maximum SFM splitting among the first eight mode pairs), whereas $\Delta f_8$ is approximately $14.08$~GHz in SAF (the maximum SAF splitting among these pairs) and $6.03$~GHz in SFM.

Interesting differences between SWs in SAF and SFM are also observed in the mode profiles, particularly in the phase of the oscillations. In SFM, since the magnetization in both stripes is oriented in the same direction, the magnetization precession in both stripes has the same sense of rotation. Consequently, the two components of the magnetization oscillate in phase for the A modes and out of phase for the O modes. As can be seen from the profiles in Fig.~\ref{fig: mode-profiles-5nm}(b), the frequency order of the A modes and O modes in SFM is the opposite of that in SAF; that is to say, the A modes have a higher frequency than the O modes. 
This behavior is consistent with the preserved inversion symmetry and reciprocal dispersion of the ideal SFM bilayer, which allow counterpropagating waves of the same frequency and wavelength to form standing-wave profiles.
Interestingly, the continuous phase change is still observed for the $y$ component of the magnetization. This indicates that the influence of intra-stripe dipolar interactions (as in the Damon--Eshbach configuration) is enhanced in SFM with respect to the isolated stripe.  Further confirmation of reciprocity in SFM stripes is the lack of asymmetry in their SW profiles.

\subsection{\label{subsec: saf-geometrical}{Geometrical tuning of SAF spin-wave modes}
}

\subsubsection{\label{subsec: saf-thickness}Thickness dependence}

So far, we have investigated SAF and SFM composed of thin ferromagnetic stripes ($h=5$~nm) to satisfy one of the main assumptions of the analytical model.
Increasing the stripe thickness modifies both intrastripe and interstripe magnetostatic interactions. To investigate whether stronger magnetostatic interactions introduce new
effects, we perform numerical simulations for SAF composed of CoFeB stripes with a fixed width of $w=200$~nm and a fixed nonmagnetic spacer thickness of $d=10$~nm, while varying the stripe thickness. The results are presented in Fig.~\ref{fig: spectra-thickness}(a).

Since the dependence of the mode frequencies on the stripe thickness is complex, we restrict the discussion to the colored regions of the spectra. Analysis of the SW profiles
allows us to associate some of the modes marked by black dots, whose frequencies decrease with increasing $h$, with perpendicular standing SWs or modes resulting
from their hybridization with width-quantized modes, which are outside the scope of this paper.

For the A modes, the frequency changes with $h$ much less than for the O modes. For example, for the  A1 mode, the frequency increases monotonically from $f=2.62$~GHz at $h=1$~nm to $f=5.79$~GHz at $h=50$~nm.
The $f(h)$ dependences of higher-order A modes become nonmonotonic, with maxima shifting towards smaller $h$ as the mode number increases. In contrast, the frequency of the O modes initially increases more rapidly with increasing $h$. For example, the frequency of O1 increases from $5.03$~GHz at $h=1$~nm to a maximum of $19.17$~GHz  among the identified points at $h=32$~nm, crossing higher-order A branches as the stripe thickness increases.

The different thickness dependences of the A and O modes initially increase their frequency gaps, although higher-order pairs reach maxima and subsequently decrease,
as shown in Fig.~\ref{fig: spectra-thickness}(c).
The gap between the first-order modes, $\Delta f_1$, increases from $2.41$~GHz to $11.76$~GHz when the thickness increases from $1$ to $20$~nm. In the wider range of identified data, it reaches a maximum of $13.54$~GHz at $h=32$~nm, outside the range displayed in panel (c).
Interestingly, at small stripe thicknesses, the frequency gaps between some higher-order A and O modes are larger than that of the first-order pair; for example, at $h=8$~nm, $\Delta f_1=7.87$~GHz, while $\Delta f_2=9.05$~GHz. This ordering changes with $h$: at $h=20$~nm, $\Delta f_1=11.76$~GHz is slightly larger than $\Delta f_2=11.74$~GHz. Comparing the first and eighth pairs at $h=15$~nm instead gives $\Delta f_1=10.48$~GHz and $\Delta f_8=5.83$~GHz.

The larger initial gradient for O than for A modes is compared with the analytical model in Fig.~\ref{fig: spectra-thickness}(b). The agreement is very good at small $h$, but becomes worse as this thickness increases.
 The discrepancy between the model and the simulation at larger $h$ may reflect nonuniform SW profiles across the stripe thickness, changes in the effective boundary conditions at the lateral edges, and nonreciprocal effects neglected in the standing-wave approximation. To clarify this, we analyze the SW profiles for the selected structure in Sec.~\ref{sssec: saf-mode-analysis-20nm}.

The weak sensitivity of the A modes and the much stronger initial sensitivity of the O modes to changes in $h$ are intriguing, as they may allow the O-mode frequencies to be tuned selectively in a symmetric SAF. 
Since A modes have in-phase oscillations of $m_y$ between the stripes, while O modes have out-of-phase oscillations, their self- and mutual dipolar fields contribute differently to the restoring fields. Together with their different spatial profiles, this can account for their different thickness dependences.

Another interesting property that can be seen in Fig.~\ref{fig: spectra-thickness}(a) is the multiple crossings between the different modes as a function of $h$. At small $h$, the O modes simply cross the A modes without an anticrossing gap, indicating that the two types of mode are independent of each other. This supports the mode-by-mode bilayer approximation used in the
analytical model, in which different transverse mode orders are treated
independently.

\begin{figure*}[htp!]
\centering
\begin{tabular}{c}
\includegraphics[page=1,width=0.95\textwidth]{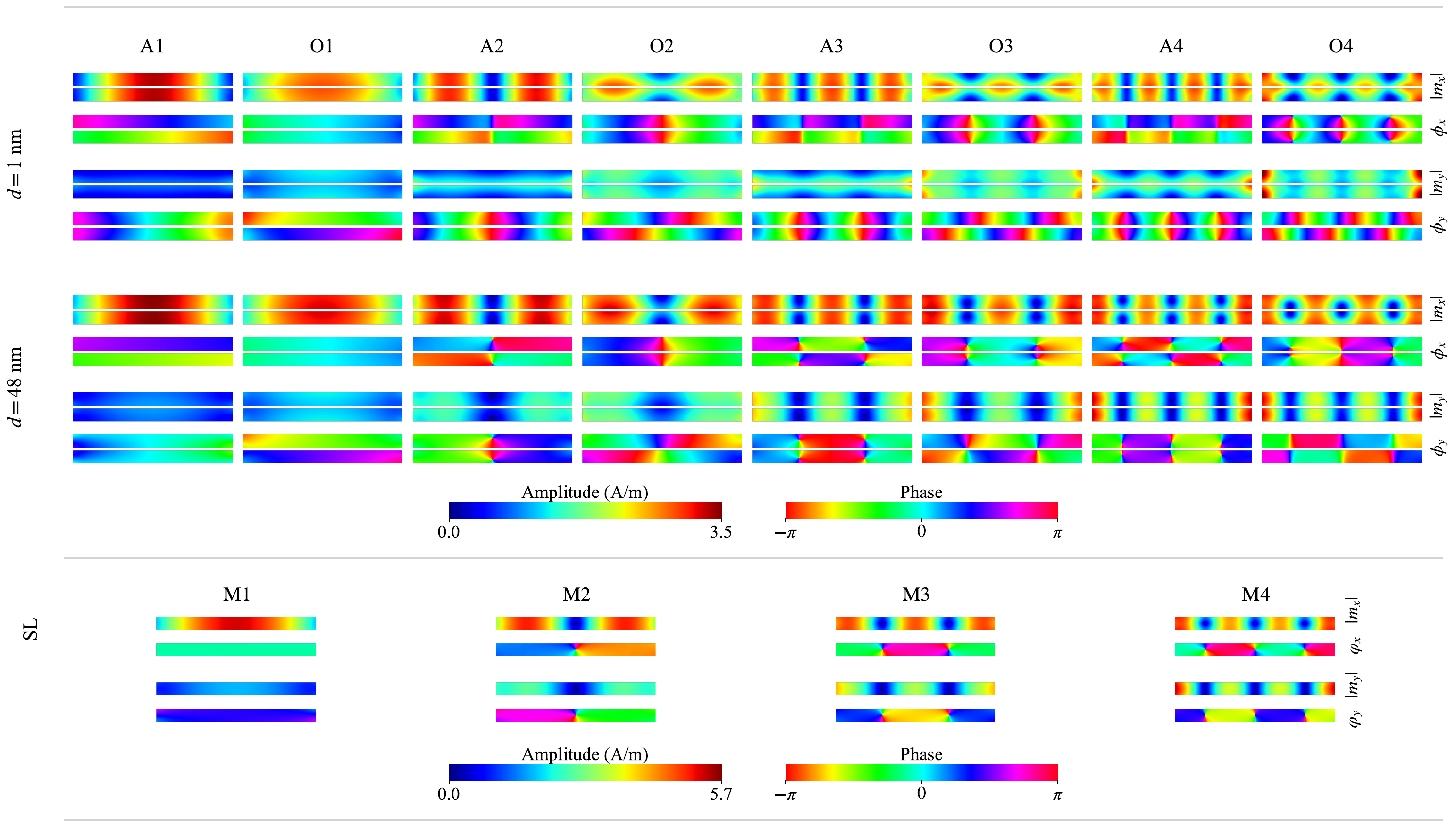}
\put(-477,276){\large (a)}
\put(-416,276){$200 \times 20\,\mathrm{nm}^2$}
\put(-458,272){\includegraphics[width=0.07\textwidth]{Pic/icon_AFM.png}}
\put(-477,92){\large (b)}
\put(-458,88){\includegraphics[width=0.07\textwidth]{Pic/icon_SL.png}}
\end{tabular}
\caption{
(a) Dynamic magnetization amplitude and phase profiles of the A modes A1--A4 and O modes O1--O4 in the SAF at the spacer thicknesses indicated in the figure.
 The arrangement does not represent the order of increasing eigenfrequency.
(b) Corresponding amplitude and phase profiles of the single-stripe modes M1--M4 in an isolated CoFeB nanostripe. Each magnetic stripe has a cross section of $200\times20~\mathrm{nm}^2$
}
\label{fig: mode-profiles-20nm}
\end{figure*}

\subsubsection{\label{subsec: saf-width}Width dependence}

Figure~\ref{fig: spectra-width}(d) shows the SAF eigenfrequencies as a function of stripe width $w$ at fixed thickness $h=20$~nm and separation $d=2$~nm; the inset gives the corresponding A--O splittings. The frequencies decrease as the width increases, consistent with decreasing transverse wave numbers $k_n(w)$. The O branches generally decrease more slowly than the A branches over the plotted range. The splittings nevertheless need not vary monotonically: several higher-order pairs reach nearly the same maximum of approximately $17$~GHz, with the peak shifting to larger widths as the mode order increases.

The nearly common peak height can be understood within the same analytical model used above. 
The SAF splitting is given explicitly by
Eq.~\eqref{eq:III-saf-gap-k} of the Supplemental Material, with
$G_c(k)=M_sC(k)$. The coupling factor in Eq.~\eqref{eq:Cgap} satisfies
$C(k)\to0$ as $|k|\to0$ and as $|k|\to\infty$.
Using these limits in Eq.~\eqref{eq:III-saf-gap-k}
shows that the SAF splitting vanishes in both limits
but remains finite at intermediate wave numbers,
implying a maximum between them.
As derived in Sec.~\ref{sec:sm-saf-width-maximum} of the Supplemental Material, solving $\mathrm{d}\Delta f^{\mathrm{SAF}}/\mathrm{d}k=0$
using the material parameters of the present system, with $h=20$~nm and $d=2$~nm, gives
$k_{\max}\simeq0.03860~\mathrm{nm}^{-1}$ and $\Delta f_{\max}\simeq17.32$~GHz, close to the numerical peak value of approximately $17.28$~GHz. 
Changing $w$ changes the wave number sampled by each confined mode. Within this approximation, different mode pairs therefore follow the same function $\Delta f^{\mathrm{SAF}}(k)$ and reach its maximum when $k_n(w)=k_{\max}$. Higher-order modes require larger widths to reach this wave number, explaining the systematic shift of the peaks in the inset.

The common peak therefore identifies a characteristic splitting scale for the specified material, thickness, and spacer, while the stripe width selects which transverse mode approaches it. It is a maximum of the spectral splitting within this approximation, rather than a direct measurement of the largest dipolar coupling field. 
The SFM width sweep exhibits behavior similar to that of SAF, but with a smaller maximum splitting of approximately $14.13$~GHz, whereas the same analytical
approximation predicts a maximum of approximately $12$~GHz under identical material and geometrical parameters.
Predicting the stripe width at which each mode reaches
its maximum requires the corresponding relation $k_n(w)$,
including the effect of dipolar pinning.
The model therefore explains the nearly common maximum
splitting, while quantitative differences can arise from
mode-dependent profiles and inter-mode coupling not captured by the
mode-by-mode bilayer approximation; uncertainty in the numerical mode-pair
assignments can also affect the comparison.

Taken together, the thickness and width sweeps indicate that $h\simeq20$~nm and $w = 200$~nm is a reasonable selection. There is substantial A--O frequency splitting in the thickness sweep [Fig.~\ref{fig: spectra-thickness}(c)], while the low-frequency branches remain sufficiently separated from the perpendicular standing SWs [Fig.~\ref{fig: spectra-thickness}(a)]. Similarly, the width sweep shows considerable splitting for the lower-order modes and, at $w = 200$~nm, $\Delta f_2$ reaches a maximum [see Fig.~\ref{fig: spectra-width}(d), inset]. Therefore, the $200\times20~\mathrm{nm}^2$  cross section offers a practical balance between substantial dipolar splitting and identifiable mode branches while remaining at the edge of the analytical model's applicability [Fig.~\ref{fig: spectra-thickness}(b)]. This makes it a suitable reference geometry for examining the spatial profiles of the strongly coupled stripes.

\begin{figure*}[t!]
\centering
\begin{tabular}{cc}
\makebox[0.43\textwidth][l]{\large (a)\hspace{0.5em}\raisebox{-0.25\height}{\includegraphics[width=0.08\textwidth]{Pic/icon_FM.png}}\hspace{0.5em}$200\times20~\mathrm{nm}^2$}
&\makebox[0.43\textwidth][l]{\large (b)}\\[2pt]
\includegraphics[page=1,width=0.43\textwidth]{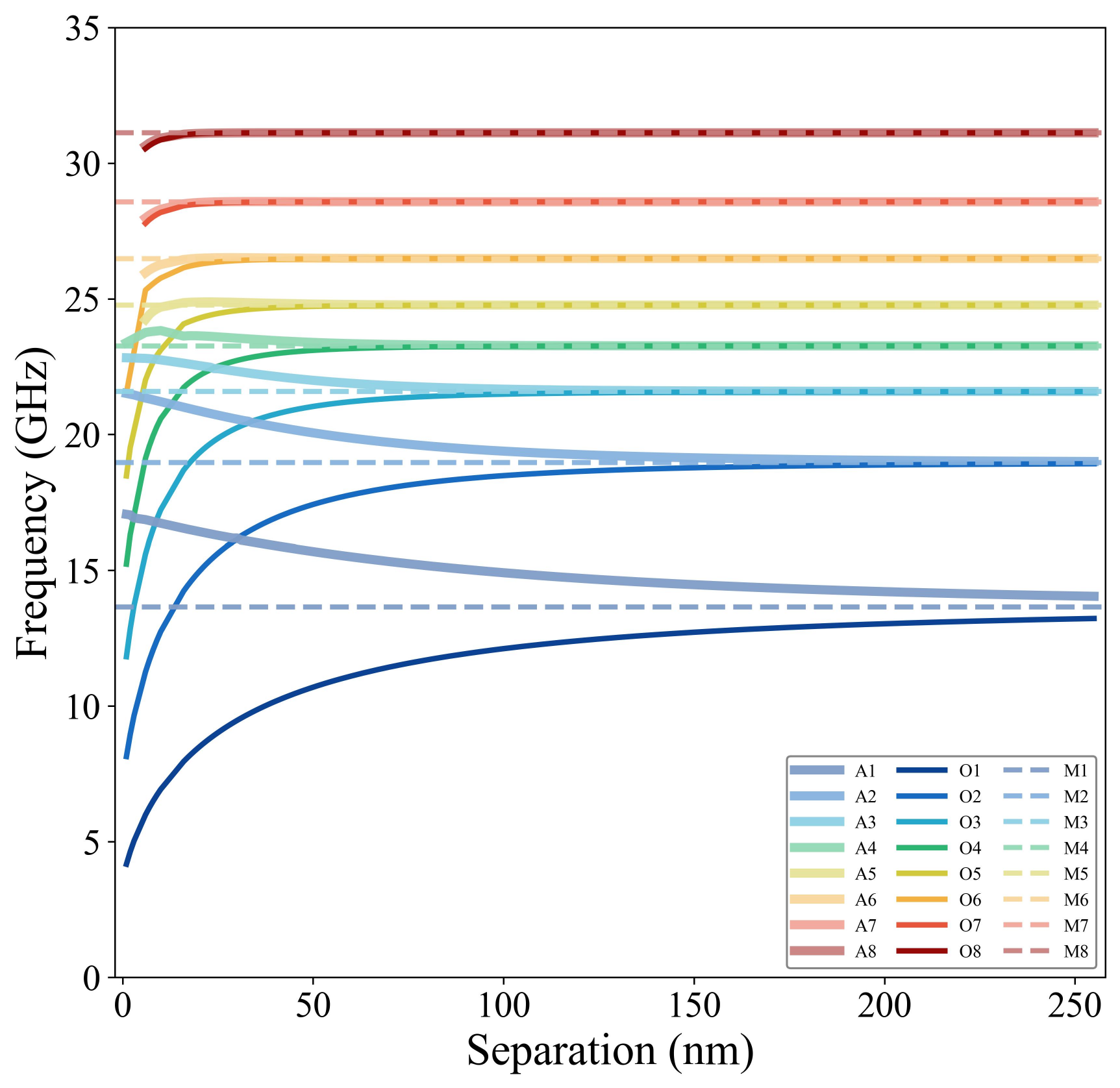}
&
\includegraphics[page=1,width=0.43\textwidth]{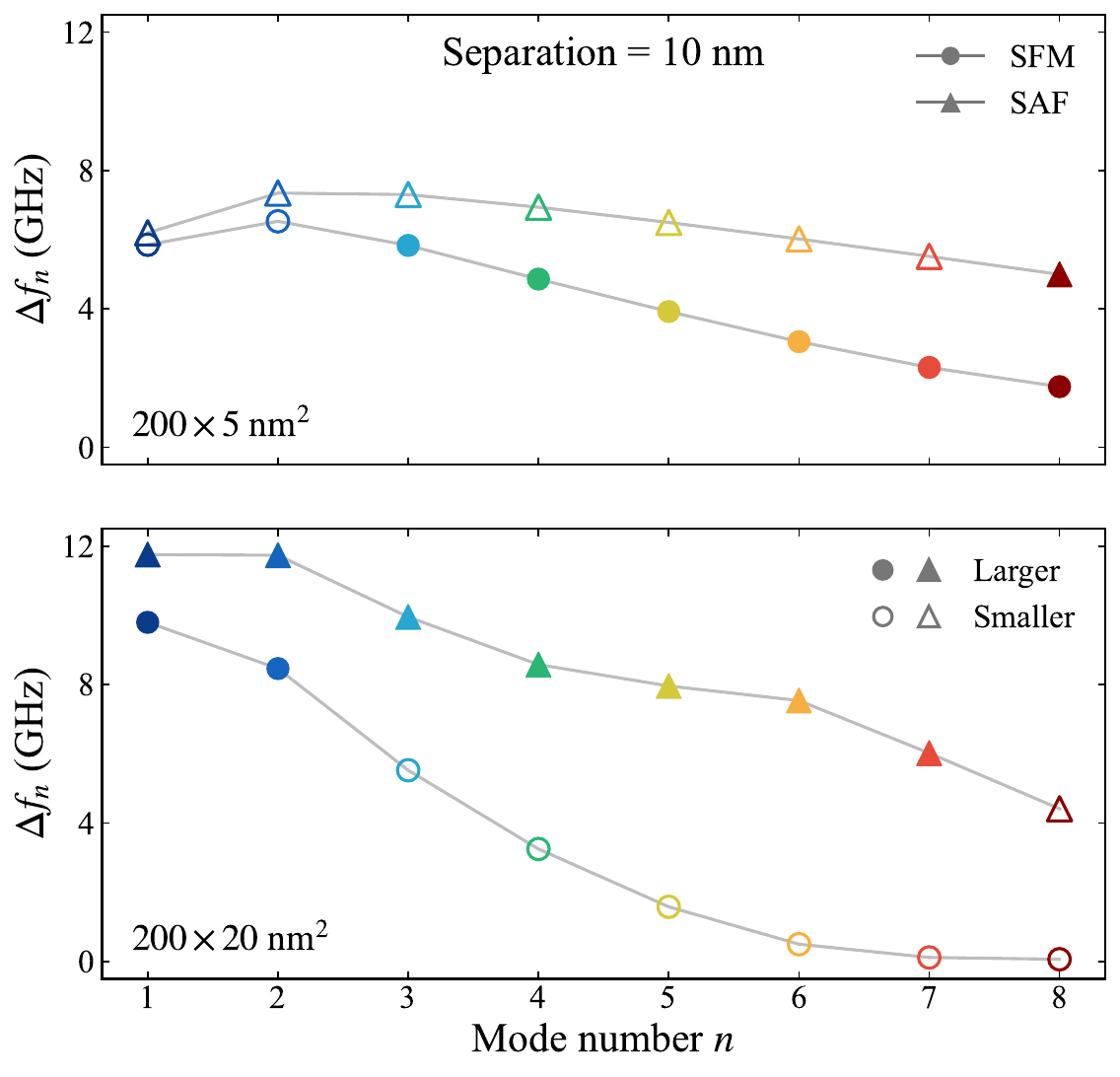}
\end{tabular}
\caption{(a) SW eigenfrequencies versus surface-to-surface separation $d$ for the SFM configuration of CoFeB stripes with a $200\times20~\mathrm{nm}^2$ cross section. Dashed horizontal lines denote the isolated-stripe modes M1--M8. The corresponding SAF spectrum is given in
Fig.~\ref{fig: sm-saf-separation-20nm} in Sec.~\ref{sec:sm-saf-separation-20nm} of the Supplemental Material. 
(b) A--O splitting $\Delta f_n=|\operatorname{Re}f_{n,\mathrm{A}}^{\mathrm{eig}}-\operatorname{Re}f_{n,\mathrm{O}}^{\mathrm{eig}}|$ for SFM (circles) and SAF (triangles), comparing $h=5$ and $20$~nm at $w=200$~nm and $d=10$~nm.
Filled (open) symbols indicate the larger (smaller) splitting when comparing the two stripe thicknesses for the same mode number and magnetic configuration.}
\label{fig: full-mode-profiles-20nm}
\end{figure*}

\subsection{\label{sssec: saf-mode-analysis-20nm} Spin waves in thick SAF and SFM
}

\subsubsection{Mode analysis}
The SW profiles for the SAF with a $200\times20~\mathrm{nm}^2$ cross section and a separation of $d=1$~nm are shown in Fig.~\ref{fig: mode-profiles-20nm}(a). 
The continuous  phase variation and transverse asymmetry along the $x$ axis
already identified for stripes with $h=5$~nm [Fig.~\ref{fig: mode-profiles-5nm}(a)] are also present here. 
The SW profiles exhibit two additional features compared with those for stripes with $h=5$~nm:  
(i) the amplitude varies across the thickness. For example, for the A modes, the amplitude of the $m_y$ component is localized at the facing surfaces of the two stripes  [e.g., see the internal edges in A3 or A4], whereas for the O modes, this localization occurs in the $m_x$ component [e.g., O3 and O4]. 
(ii) The SW amplitude is concentrated at the lateral edges of the stripes, which is particularly evident in the $m_y$ component of higher-order modes (see, for instance, modes A4 and O4).

The asymmetry of the SW amplitude across the stripe thickness can be understood by recognizing that the quantized modes along the width of the SAF stripe can be considered magnetostatic waves in the Damon--Eshbach configuration~\cite{DAMON1961}. Their defining feature in thin films is localization to the top or bottom surface. The surface at which they are localized depends on the direction of SW propagation, or alternatively, the orientation of the magnetization. Nevertheless, in a single stripe, which possesses inversion symmetry, the amplitudes shown in Fig.~\ref{fig: mode-profiles-20nm}(b) are approximately uniform across the thickness, consistent with a superposition of waves with the same frequency and wavelength (at $k_n \propto n\pi/w$, $n$ being a positive integer) propagating in opposite directions. For the lower-order modes, this approximate uniformity is consistent with the stripe thickness being smaller than the characteristic Damon--Eshbach penetration depth, i.e., 
$|k_n|h\ll1$~\cite{Grundberg1981, DAMON1961}. However, the condition $h\ll w$ alone is insufficient, since $|k_n|$ increases with mode order and for higher-order modes or larger stripe thicknesses, the modes become nonuniform across the thickness [see 
Fig.~\ref{fig:sm-singlelayer-profiles-5-20} in Sec.~\ref{sec:sm-singlelayer-profiles-5-20} of the Supplemental Material].
These properties become more pronounced as the separation between the stripes decreases, consistent with their origin in interstripe magnetostatic interactions. 

\begin{figure*}[htp!]
\centering
\begin{tabular}{c}
\includegraphics[page=1,width=0.8\textwidth]{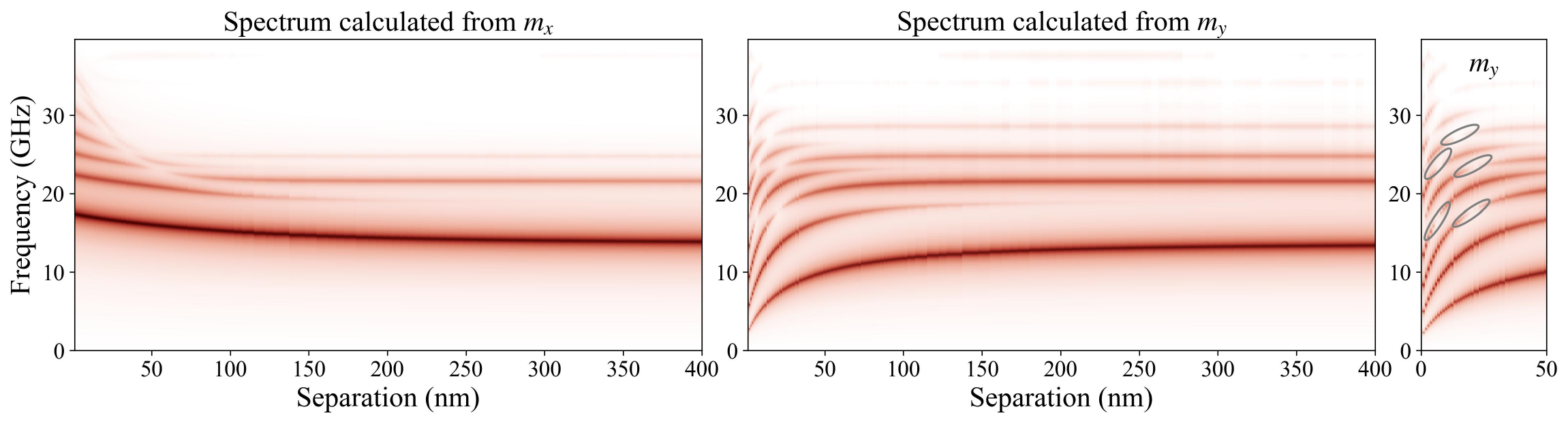} 
\put(-400,109){\large (a)}
\put(-400,80){\quad \quad \quad \quad \quad \quad  \quad $200 \times 20\,\mathrm{nm}^2$}
\put(-384,75){    \includegraphics[width=0.08\textwidth]{Pic/icon_AFM.png}}
\put(-210,109){\large (b)}
\\
\includegraphics[page=1,width=0.8\textwidth]{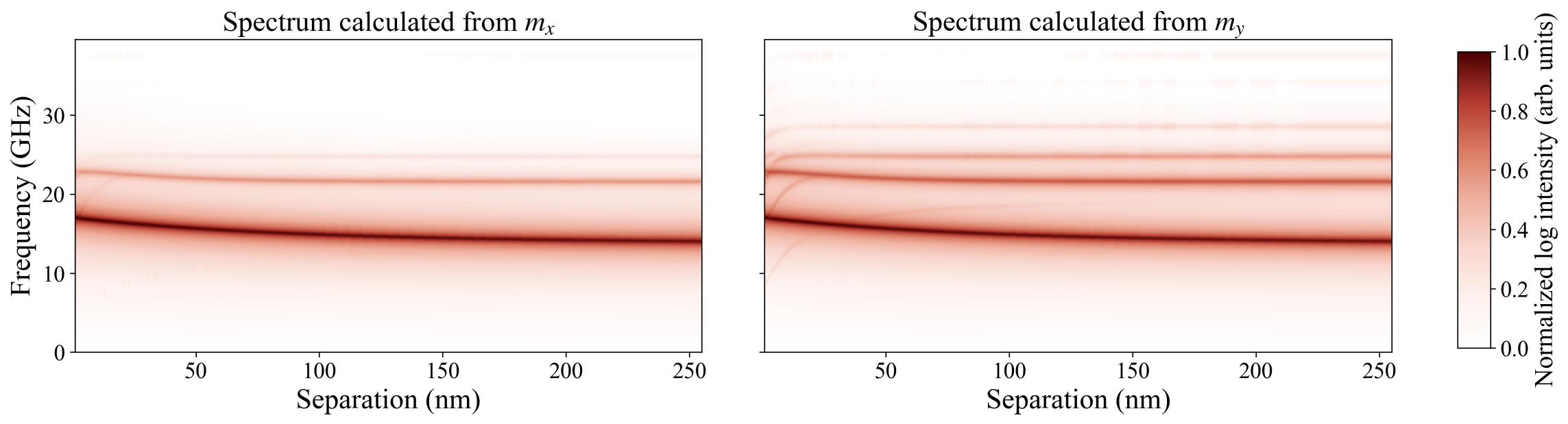} 
\put(-400,109){\large (c)}
\put(-400,81){\quad \quad \quad \quad \quad \quad  \quad $200 \times 20\,\mathrm{nm}^2$}
\put(-384,75){    \includegraphics[width=0.08\textwidth]{Pic/icon_FM.png}}
\put(-210,109){\large (d)}
\end{tabular}
\caption{
Calculated FMR spectral-intensity maps
as a function of the spacer thickness $d$ for two
CoFeB stripes with a cross section of
$200\times20~\mathrm{nm}^2$.
Panels (a) and (b) correspond to the SAF
configuration and panels (c) and (d) to the SFM configuration.
Panels (a) and (c) show the response associated with $m_x$,
and panels (b) and (d) with $m_y$.
The color scale represents the normalized logarithmic
spectral intensity after removal of the static
(zero-frequency) component.
The inset in (b) shows an enlarged view for
$d<50$~nm; the ellipses mark the local intensity
reductions discussed in the text.
For each configuration, the two component spectra
are normalized to a common maximum over both
components, all separations, and all frequencies.
Normalization is performed independently for SAF
and SFM; therefore, the color scales allow comparison
between components within each configuration,
but not between configurations.
}
\label{fig: fmr-spectra-20nm}
\end{figure*}

\subsubsection{Suppression of the SFM mode splitting at finite dipolar coupling}

Figure~\ref{fig: full-mode-profiles-20nm}(a) shows the SW eigenfrequencies as a function of separation $d$ for the SFM configuration of stripes with a $200\times20~\mathrm{nm}^2$ cross section. The corresponding SAF spectrum is presented in Fig.~\ref{fig: sm-saf-separation-20nm}(a) in Sec.~\ref{sec:sm-saf-separation-20nm} of the Supplemental Material. Figure~\ref{fig: full-mode-profiles-20nm}(b) compares the A--O splittings for the SAF and SFM configurations at $h=5$ and $20$~nm.
These spectra reveal a marked contrast between the two magnetic configurations. For SAF, the separation dependence is qualitatively similar to that at $h=5$~nm, but the A--O splitting is larger. In SFM, however, the higher-order A and O branches become nearly coincident, starting from approximately $n=6$, while the corresponding SAF splittings remain appreciable. Thus, increasing the stripe thickness does not produce the same spectral signature of the interstripe interaction in the two magnetic configurations.

The central distinction is between suppression of the frequency splitting and disappearance of the dipolar coupling itself. As derived in Sec.~\ref{sec:sm-sfm-cancellation} of the Supplemental Material, the squared-frequency difference in the symmetrized standing-wave approximation contains $G_{c,n}(H_{y,n}-H_{x,n})$ for SFM, but $G_{c,n}(H_{x,n}+H_{y,n})$ for SAF. Here, $G_{c,n}$ is the interstripe dipolar coupling scale, while $H_{x,n}$ and $H_{y,n}$ are the restoring fields associated with the two orthogonal dynamic magnetization components [Eq.~\eqref{eq:rest_fields}]. The SFM splitting can therefore be suppressed when the restoring fields nearly compensate, even though $G_{c,n}$ remains finite. In the limiting case of equal restoring fields, the two SFM frequencies coincide within this approximation, but both retain a coupling-dependent shift from the isolated-stripe frequency at lower separation.
As illustrated by Eqs.~\eqref{eq:III-degenerate} and
\eqref{eq:III-SAF-at-equal-fields} of the Supplemental Material, equal
restoring fields give zero splitting in SFM within the symmetrized
standing-wave approximation but a finite splitting in SAF, despite finite
interstripe coupling in both configurations. 

Thickness controls access to this compensation regime through the self-dipolar factor. Since $H_{y,n}-H_{x,n}=M_s(2F_n-1)$, setting $F_n=1/2$ makes the restoring-field difference vanish and hence suppresses the SFM splitting within the symmetrized standing-wave approximation. In contrast, the sum $H_{x,n}+H_{y,n}=M_s(1+2Dk_n^2)$ remains positive. Using the sampled expression $F_n\simeq(1-e^{-|k_n|h})/(|k_n|h)$, the condition $F_n=1/2$ is reached at $|k_n|h\simeq1.59$. With the illustrative transverse quantization $k_n\simeq n\pi/w$, this gives $n\simeq1.59w/(\pi h)$. For $w=200$~nm, the compensation condition therefore lies near $n\simeq5$ for $h=20$~nm and $n\simeq20$ for $h=5$~nm, corresponding approximately to the fifth and twentieth transverse harmonics, respectively. This shift provides a qualitative explanation for the suppression at substantially lower transverse order in the thicker stripes. The harmonic estimates are not direct assignments of numerical mode-pair indices: confinement, dipolar pinning, and mode mixing affect the quantitative correspondence. Exact cancellation is a result of the symmetrized standing-wave approximation; the full system can retain a residual splitting.

These results show that a small A--O frequency separation alone is insufficient evidence for dynamically decoupled stripes. The same dipolar interaction can produce a pronounced splitting in SAF and a near-degeneracy in SFM. Magnetic configuration and stripe thickness therefore provide complementary controls over the spectral manifestation of interstripe coupling, beyond simply changing its strength through the spacer thickness.

\section{Proposal for measurements}
\label{subsec: fmr-response}

To measure SW spectra in SAF or SFM, we propose using broadband FMR. In this method, the magnetic system is excited by a homogeneous microwave magnetic field, which is produced by a microwave current flowing through a metallic stripe.
Peaks in the absorbed energy at selected frequencies reflect the excitation of SW modes that couple to the microwave field.
Depending on the experimental configuration, including the position of the bilayered stripe relative to the signal line of a coplanar waveguide~\cite{Yamaguchi2008}, the microwave magnetic field ($\mathbf{h}^{\mathrm{rf}}$) can be predominantly polarized along the $x$ or $y$ axis in the assumed coordinate system (see Fig.~\ref{fig: geometry}) and can therefore be effectively coupled to the spatially averaged $m_x$ or $m_y$ magnetization components, respectively.

To calculate the FMR intensity, we use FEM simulations 
and Eqs.~\eqref{eq:intensity}--\eqref{eq:totalspectrum}.
The resulting spectral weights depend on the coherent spatial integral of the dynamic magnetization over both stripes and characterize relative mode visibility rather than absolute microwave absorption.
The calculated FMR spectra of the SAF and SFM
($200\times20~\mathrm{nm}^2$ cross section) as a function
of separation are shown as color maps in
Fig.~\ref{fig: fmr-spectra-20nm} for the two microwave-field
polarizations, $\mathbf{h}^{\mathrm{rf}}=h^{\mathrm{rf}}_0\hat{x}$
and $\mathbf{h}^{\mathrm{rf}}=h^{\mathrm{rf}}_0\hat{y}$.
The corresponding spectra for stripes with a thickness
of $h=5$~nm are provided in 
Fig.~\ref{fig: sm-fmr-spectra-5nm} in Sec.~\ref{sec:sm-fmr-spectra-5nm} of the Supplemental Material.

\subsection{\label{sssec: saf-fmr-20nm} Ferromagnetic resonance spectra of SAF}

The preferential excitation of A or O modes for each
microwave-field polarization follows from the relative
phases of the dynamic magnetization in the two stripes,
illustrated in Fig.~\ref{fig: geometry}(b).
For the O modes, the $m_x$ components oscillate in phase, whereas the $m_y$ components oscillate out of phase.
For the A modes, the opposite phase relations apply.
Accordingly, the spectra in Figs.~\ref{fig: fmr-spectra-20nm}(a) and \ref{fig: fmr-spectra-20nm}(b) predominantly select O modes in the $m_x$ channel and A modes in the $m_y$ channel.
For identical stripes and a uniform microwave field, this polarization selectivity follows exactly from the midplane-reflection symmetry: A modes are dark in the $m_x$ channel, whereas O modes are dark in the $m_y$ channel.

Since the microwave field is homogeneous, the FMR signal is expected to be strongest for modes with approximately symmetric transverse profiles [A1, A3, O1, O3, etc.; see Fig.~\ref{fig: mode-profiles-5nm}(a)].
For antisymmetric profiles, contributions from opposite sides of a stripe tend to cancel in the spatial integral.
Indeed, this is largely the case in Figs.~\ref{fig: fmr-spectra-20nm}(a) and \ref{fig: fmr-spectra-20nm}(b).
However, at small separations between the stripes (approximately $d<100$~nm), nominally antisymmetric modes, such as O2 and O4 in the $m_x$ channel and A2 and A4 in the $m_y$ channel, acquire visible intensity.
This results from the breaking of the approximate parity of the transverse profiles by the dynamic magnetostatic interaction between the stripes, as seen in the profiles in Fig.~\ref{fig: mode-profiles-20nm}(a) for $h=20$~nm and Fig.~\ref{fig: mode-profiles-5nm}(a) for $h=5$~nm.
The nonreciprocal dipolar interaction reduces the spatial cancellation without breaking the SAF midplane-reflection symmetry.
This effect is not captured by the symmetrized standing-wave approximation used for the confined SAF modes, which neglects the odd, nonreciprocal part of the interstripe dipolar interaction.

A further feature is the local reduction in the intensity of individual lines at small separations ($d<10$~nm), highlighted in the inset of Fig.~\ref{fig: fmr-spectra-20nm}(b).
This may result from partial cancellation of the spatially integrated dynamic magnetization as the mode profiles change with separation. Stronger interstripe interactions and the associated changes in dipolar pinning may contribute to this behavior. A more detailed discussion is given in Sec.~\ref{sec:sm-fmr-selection-rules} of the Supplemental Material.

\subsection{Ferromagnetic resonance spectra of SFM}
\label{sssec: sfm-fmr-20nm}

We now examine the SFM configuration, in which the equilibrium magnetizations of the two stripes are parallel and the transverse bilayer dispersion is reciprocal.
The SFM spectra are shown in Figs.~\ref{fig: fmr-spectra-20nm}(c) and \ref{fig: fmr-spectra-20nm}(d).
As discussed above, the interstripe phase relations [Fig.~\ref{fig: geometry}(c)] and transverse symmetry favor the odd-indexed A modes (A1, A3, etc.) in both SFM spectra, since both dynamic components oscillate in phase in the two stripes for the A modes and out of phase for the O modes.
The two polarization channels need not have equal spectral weights, however, since the precession is elliptical and the spatial integrals of $m_x$ and $m_y$ are generally different.
In the ideal SFM structure, the twofold rotation symmetry $C_{2z}$ forbids the A2, A4, $\ldots$ and O1, O3, $\ldots$ modes under uniform transverse excitation, within the approximate transverse-parity classification used here. By contrast, the O2, O4, $\ldots$ modes are symmetry-allowed but can have very small intensities. This distinction explains why the spectra are dominated by A1, A3, $\ldots$ while faint additional lines may be present. The selection rules are summarized in Table~\ref{tab:sm-fmr-selection-summary} and discussed in Sec.~\ref{sec:sm-fmr-selection-rules} of the Supplemental Material.

\section{Conclusions}
We have investigated SW dynamics in dipolarly coupled CoFeB bilayer nanostripes in the SAF and SFM configurations using finite element eigenmode calculations, micromagnetic simulations, and an analytical model.

Shape anisotropy keeps both magnetic alignments stable at zero field, and modifying only the geometry of the stripe ends allows either alignment to be prepared by a sequence of longitudinal fields. Lateral confinement and dipolar pinning give every width mode a nonzero transverse wave number, so the stripes remain dynamically coupled even at zero longitudinal wave vector ($k_z=0$), where the coupling of uniformly precessing extended films vanishes.  The resulting A--O splitting remains large for spacers much thicker than those required for RKKY coupling, reaching about 12~GHz for 20-nm-thick SAF stripes separated by 10~nm, and for thin stripes it is well reproduced by the analytical model.

 The relative magnetic alignment changes how this coupling shapes the spectrum. In the SAF, the splittings are generally larger, and the nonreciprocal dipolar interaction makes the mode profiles asymmetric across the stripe width.
 In 20-nm-thick SFM stripes, by contrast, the higher-order A and O modes remain nearly degenerate even at small separations, so a small A--O splitting is not evidence of decoupled stripes. 
 The analytical model attributes this suppression to the near equality of the restoring fields acting on the in-plane and out-of-plane dynamic magnetization components near the mode order $n\simeq1.59\,w/(\pi h)$, which reduces the splitting in the SFM but not in the SAF.

The FMR spectra provide experimentally accessible signatures of the magnetic configuration. In the SAF, microwave fields polarized along $x$ and $y$ selectively excite the O and A modes, respectively, whereas in the SFM both polarizations predominantly excite the A modes. At separations below about 100~nm, the nonreciprocal dipolar interaction in the SAF also makes modes with antisymmetric transverse profiles visible under uniform excitation.

 The SW spectrum and FMR response of dipolarly coupled nanostripes can thus be reconfigured at zero field by switching the relative magnetic alignment, which in RKKY-coupled SAFs is fixed by the spacer thickness. Extending this analysis to propagating modes with $k_z\neq0$ is a natural next step toward reconfigurable waveguide-based magnonic devices, such as directional couplers.

\section*{Data Availability}
The numerical data and Python code underlying Fig.~\ref{fig: spectra-separation-5nm}(a--d) are openly available in Zenodo~\cite{Memarzadeh2026dataset}.

\begin{acknowledgments}

The authors thank K.~Szulc for providing the initial COMSOL model, which is adapted for the present study, and for helpful scientific discussions.
The study has received financial support from the National Science Centre of Poland, (JWK and SM) Grant No. UMO-2021/43/I/ST3/00550, (MK) Grant No. UMO-2020/37/B/ST3/03936, (OT and MK) Grant No. UMO-2023/49/B/ST3/02920, and (SM) Grant No. UMO-2021/41/B/ST3/04475.
CA was supported by the “MagTop” project (FENG.02.01-IP.05-0028/23) carried out within the “International Research Agendas” programme of the Foundation for Polish Science, co-financed by the European Union under the European Funds for Smart Economy 2021–2027 (FENG). The 
contribution of the Norwegian Financial Mechanism 2014–2021, Project POLS No. UMO-
2020/37/K/ST3/02450, is also acknowledged by OT.
\end{acknowledgments}

\section*{Author Contributions}
S.M. developed the numerical model and performed the COMSOL computations. O.T. developed the theoretical model. K.B. performed the MuMax+ computations. S.M., M.K., and J.W.K. contributed to conceptualization and writing the first draft of the manuscript. S.M., O.T., M.K., and J.W.K. contributed to model analysis. O.T., C.A., M.K., and J.W.K. contributed to funding acquisition. All co-authors participated in discussions and manuscript revisions.

\bibliography{sorsamp}

\clearpage
\setcounter{section}{0}
\setcounter{subsection}{0}
\setcounter{subsubsection}{0}
\setcounter{equation}{0}
\setcounter{figure}{0}
\setcounter{table}{0}

\renewcommand{\theequation}{S\arabic{equation}}
\renewcommand{\thefigure}{S\arabic{figure}}
\renewcommand{\thetable}{S\arabic{table}}

\renewcommand{\theHequation}{supp.\arabic{equation}}
\renewcommand{\theHfigure}{supp.\arabic{figure}}
\renewcommand{\theHtable}{supp.\arabic{table}}
\renewcommand{\theHsection}{supp.\arabic{section}}
\renewcommand{\theHsubsection}{\theHsection.\arabic{subsection}}
\renewcommand{\theHsubsubsection}{\theHsubsection.\arabic{subsubsection}}

\onecolumngrid

\begin{center}

{\Large\bfseries Supplemental Material for:\\[2pt]
Spin Waves in Dipolarly Coupled Synthetic Magnetic Nanostripes\par}

\vspace{8pt}

{\normalsize
Sara Memarzadeh$^{1}$,
Olena Tartakivska$^{2}$,
Kacper Brzuszek$^{3}$,
Carmine Autieri$^{1}$,
Maciej Krawczyk$^{2}$, and
Jaros{\l}aw W. K{\l}os$^{2}$\par}

\vspace{6pt}

{\small\itshape
$^{1}$International Research Centre Magtop, Institute of Physics, Polish Academy of Sciences, Aleja Lotników 32/46, 02-668 Warsaw, Poland\par
$^{2}$Institute of Spintronics and Quantum Information, Faculty of Physics and Astronomy, Adam Mickiewicz University, Uniwersytetu Poznańskiego 2, 61-614 Poznań, Poland\par
$^{3}$Independent Researcher, Prudnik, Poland\par}

\vspace{4pt}

{\small\normalfont
\href{mailto:sara.memarzadeh@amu.edu.pl}{sara.memarzadeh@amu.edu.pl},
\href{mailto:maciej.krawczyk@amu.edu.pl}{maciej.krawczyk@amu.edu.pl},
\href{mailto:klos@amu.edu.pl}{klos@amu.edu.pl}\par}

\end{center}

\vspace{4pt}
\twocolumngrid

\section{Analytical bilayer model for transverse spin-wave modes}
\label{sec:sm-bilayer-model}

\subsection{Geometry and notation}

We consider two identical ferromagnetic layers separated by a nonmagnetic
spacer. The coordinate system is the same as in the main text: $x$ is
directed across the waveguide width, $y$ across the thickness, and $z$
along the waveguide axis. Each magnetic layer has thickness $h$, the
surface-to-surface separation is $d$, and the center-to-center separation
is therefore $h+d$. The equilibrium magnetization is directed along $z$.
We set the external static field to zero and consider $k_z=0$.

The reference problem is first solved for two layers that are infinite
along $x$ and $z$. The upper layer (1) occupies
$d/2<y<d/2+h$, whereas the lower layer (2) occupies
$-d/2-h<y<-d/2$. Their equilibrium magnetizations are
\begin{equation}
 \mathbf M_{01}=\Ms\hat{\mathbf z},\qquad
 \mathbf M_{02}=\sigma\Ms\hat{\mathbf z},
 \label{eq:eqmag}
\end{equation}
where $\Ms$ is the saturation magnetization, $\sigma=+1$ denotes the
synthetic ferromagnetic (SFM) configuration, and $\sigma=-1$ denotes the
synthetic antiferromagnetic (SAF) configuration.

The total magnetization in layer $\ell$ is written as
\begin{equation}
 \mathbf M_\ell(\mathbf r,t)
 =
 \mathbf M_{0\ell}+\mathbf m_\ell(\mathbf r,t),
 \qquad
 |\mathbf m_\ell|\ll \Ms ,
 \label{eq:Mlinearization}
\end{equation}
where $\mathbf m_\ell$ is the dynamic magnetization. Only the lowest
thickness mode is retained, so the dynamic magnetization is assumed to
be uniform across each magnetic layer thickness. For a transverse Fourier component of the infinite bilayer,
\begin{equation}
 \mathbf m_\ell(x,t)=
 (m_{\ell x},m_{\ell y},0)e^{\ii kx-\ii\omega t},
 \qquad \ell=1, 2,
 \label{eq:ansatz}
\end{equation}
where $k$ is the signed transverse wave number and $\omega$ is the
angular frequency. 

Throughout this Supplemental Material, the acoustic (A) and optical (O)
labels are defined from the relative phase of the physical
out-of-plane components in the reciprocal standing-wave limit,
\begin{equation}
 m_{2y}=m_{1y}\quad(\mathrm{A}),
 \qquad
 m_{2y}=-m_{1y}\quad(\mathrm{O}).
 \label{eq:ao}
\end{equation}

\subsection{Linearized Landau--Lifshitz equations and dipolar kernels}

The lossless Landau--Lifshitz equation reads
\begin{equation}
 \frac{\partial\mathbf M_\ell}{\partial t}
 =
 -|\gamma|\mu_0
 \mathbf M_\ell\times\mathbf H_{\mathrm{eff},\ell},
 \label{eq:LL}
\end{equation}
where $|\gamma|$ is the magnitude of the gyromagnetic ratio, $\mu_0$ is
the vacuum permeability, and $\mathbf H_{\mathrm{eff},\ell}$ is the
effective magnetic field acting on layer $\ell$. Within the present model,
and in the absence of an external static field, its dynamic part
consists of the exchange field and the dipolar fields.

The exchange field is written as
\begin{equation}
 \mathbf h_{\mathrm{ex},\ell}
 =
 D\nabla^2\mathbf m_\ell,
 \qquad
 D=\frac{2A_{\mathrm{ex}}}{\mu_0\Ms^2},
 \label{eq:D}
\end{equation}
where $A_{\mathrm{ex}}$ is the exchange stiffness and $D$ has the
dimensions of a squared exchange length.

The magnetostatic field is obtained from the scalar magnetic potential,
\begin{equation}
 \mathbf h_{\mathrm d}=-\bm\nabla\phi,
 \;\;
 \phi(\mathbf r)=\frac{1}{4\pi}
 \int_V\dd^3r'\,
 \mathbf m(\mathbf r')\cdot\bm\nabla'
 \frac{1}{|\mathbf r-\mathbf r'|},
 \label{eq:potential}
\end{equation}
where the integration is performed over the volume $V$ occupied by the
magnetic material.

For the lowest order thickness mode, thickness averaging gives the
self-dipolar field. Omitting the layer index for compactness,
\begin{align}
 \overline h_x^{\mathrm{self}}
 &=-[1-F(k)]m_x,\\
 \overline h_y^{\mathrm{self}}
 &=-F(k)m_y,
 \label{eq:self}
\end{align}
where 
\begin{equation}
F(k)=\frac{1-e^{-|k|h}}{|k|h}
 \label{eq:f}
\end{equation}
is the dimensionless self-dipolar function.

It is convenient to combine the exchange and self-dipolar terms into
two field-like restoring quantities,
\begin{align}
 {H_x}(k)&=\Ms\left[Dk^2+1-F(k)\right],\label{eq:H1-continuous}\\
 {H_y}(k)&=\Ms\left[Dk^2+F(k)\right].
 \label{eq:H12}
\end{align}
Both $H_x$ and $H_y$ have the dimensions of magnetic
field. Their subscripts identify the dynamic magnetization components associated
with the corresponding restoring fields.

The thickness-averaged mutual dipolar fields can be written as
\begin{equation}
\begin{pmatrix}
 \overline h_{1x}^{(2)}\\[1mm]
 \overline h_{1y}^{(2)}
\end{pmatrix}
=
\begin{pmatrix}
 -C&-\ii S\\
 -\ii S&C
\end{pmatrix}
\begin{pmatrix}
 m_{2x}\\[1mm]m_{2y}
\end{pmatrix},
 \label{eq:mutual12}
\end{equation}
and
\begin{equation}
\begin{pmatrix}
 \overline h_{2x}^{(1)}\\[1mm]
 \overline h_{2y}^{(1)}
\end{pmatrix}
=
\begin{pmatrix}
 -C&\ii S\\
 \ii S&C
\end{pmatrix}
\begin{pmatrix}
 m_{1x}\\[1mm]m_{1y}
\end{pmatrix}.
 \label{eq:mutual21}
\end{equation}
Here, the first index identifies the layer in which the field is
evaluated, while the superscript identifies the source layer; the
overbar denotes averaging over the thickness of the receiving layer.

The dimensionless mutual-dipolar coupling functions are
\begin{align}
 C(k)&=
 \frac{2\sinh^2(|k|h/2)}{|k|h}
 e^{-|k|(h+d)},\\
 S(k)&=\sgn(k)C(k),
 \label{eq:CS}
\end{align}
where $\sgn(k)$ denotes the sign function. Equivalently,
\begin{equation}
 C(k)=
 \frac{[1-e^{-|k|h}]^2}{2|k|h}
 e^{-|k|d}.
 \label{eq:Cgap}
\end{equation}

It is useful to introduce the corresponding field-like coupling
amplitudes
\begin{equation}
 G_c(k)=\Ms C(k),\qquad
 G_s(k)=\Ms S(k).
 \label{eq:GcGs}
\end{equation}
Thus, $G_c$ and $G_s$ have the dimensions of magnetic field. The even
contribution $G_c(-k)=G_c(k)$ is independent of the sign of $k$, whereas
\begin{equation}
 G_s(-k)=-G_s(k)
\end{equation}
contains the directional information.

We also introduce the field-scaled angular frequency $\Omega$ and
the frequency conversion factor $\nu$,
\begin{equation}
 \Omega=\frac{\omega}{|\gamma|\mu_0},
 \qquad
 \nu=\frac{|\gamma|\mu_0}{2\pi},
 \label{eq:Omega}
\end{equation}
so that $\Omega$ has the dimensions of magnetic field and a field-like
eigenvalue $X$ corresponds to the ordinary frequency $f=\nu X$. With these
definitions, the four linearized Landau--Lifshitz equations reduce to a
$4\times4$ homogeneous system.

\subsection{Spin-wave dispersion of the infinite bilayer}

For the SFM configuration, the dynamical matrix is
\begin{equation}
\begingroup
\setlength{\arraycolsep}{2.4pt}
\begin{pmatrix}
 \ii\Omega&-{H_y}&-\ii G_s&G_c\\
 {H_x}&\ii\Omega&G_c&\ii G_s\\
 \ii G_s&G_c&\ii\Omega&-{H_y}\\
 G_c&-\ii G_s&{H_x}&\ii\Omega
\end{pmatrix}
\begin{pmatrix}
 m_{1x}\\m_{1y}\\m_{2x}\\m_{2y}
\end{pmatrix}=0.
\endgroup
 \label{eq:FMmatrix}
\end{equation}

Since $S(k)=\sgn(k)C(k)$, one has $G_s^2=G_c^2$ for $k\neq0$.
The characteristic equation is therefore
\begin{equation}
 \Omega^4+(4G_c^2-2{H_x}{H_y})\Omega^2
 +{H_x}^2{H_y}^2-G_c^2({H_x}+{H_y})^2=0.
 \label{eq:FMquartic}
\end{equation}

Equation~\eqref{eq:FMquartic} is quadratic in $\Omega^2$ and can be
solved exactly. The two solutions are
\begin{equation}
 \Omega_{\pm}^2(k)
 =
 {H_x}{H_y}-2G_c^2
 \pm
 G_c\sqrt{({H_x}-{H_y})^2+4G_c^2}.
 \label{eq:FMbranches_general}
\end{equation}
Here we have used $G_c\geq0$, which follows from the definition
$G_c=M_sC(k)$ with $C(k)\geq0$.

For the low-order modes for which $H_y>H_x$,
the $+$ and $-$ solutions are identified, by continuity with the corresponding
standing-wave eigenvectors, with the A and O branches, respectively. If the
restoring-field ordering reverses at larger $k$, the A/O labels must instead
be tracked through the eigenvector symmetry rather than the frequency
ordering. Hence,
\begin{align}
 \Omega_{\mathrm{A}}^2(k)
 &=
 {H_x}{H_y}-2G_c^2
 +G_c\sqrt{({H_x}-{H_y})^2+4G_c^2},
 \label{eq:FMbranchA}
 \\
 \Omega_{\mathrm{O}}^2(k)
 &=
 {H_x}{H_y}-2G_c^2
 -G_c\sqrt{({H_x}-{H_y})^2+4G_c^2}.
 \label{eq:FMbranches}
\end{align}
All quantities on the right-hand side are even in $k$, and therefore
\begin{equation}
 \Omega_{\mathrm{A}/\mathrm{O}}^{ \mathrm{SFM}}(k)
 =
 \Omega_{\mathrm{A}/\mathrm{O}}^{\mathrm{SFM}}(-k).
 \label{eq:FMreciprocal}
\end{equation}

For the SAF configuration, the corresponding matrix is
\begin{equation}
\begingroup
\setlength{\arraycolsep}{2.4pt}
\begin{pmatrix}
 \ii\Omega&-{H_y}&-\ii G_s&G_c\\
 {H_x}&\ii\Omega&G_c&\ii G_s\\
 -\ii G_s&-G_c&\ii\Omega&{H_y}\\
 -G_c&\ii G_s&-{H_x}&\ii\Omega
\end{pmatrix}
\begin{pmatrix}
 m_{1x}\\m_{1y}\\m_{2x}\\m_{2y}
\end{pmatrix}=0.
\endgroup
 \label{eq:AFMmatrix}
\end{equation}
Its determinant factorizes as
\begin{align}
 &\left[
 (\Omega+G_s)^2
 -({H_x}-G_c)({H_y}-G_c)
 \right]
 \nonumber\\[-1mm]
 &\qquad\times
 \left[
 (\Omega-G_s)^2
 -({H_x}+G_c)({H_y}+G_c)
 \right]
 =0.
 \label{eq:AFMfactor}
\end{align}
The positive-frequency branches are therefore
\begin{align}
 \Omega_{\mathrm{A}}(k)
 &=
 -G_s(k)
 +\sqrt{
 [{H_x}(k)-G_c(k)]
 [{H_y}(k)-G_c(k)]
 },
 \label{eq:AFMbranchA}
 \\
 \Omega_{\mathrm{O}}(k)
 &=
 G_s(k)
 +\sqrt{
 [{H_x}(k)+G_c(k)]
 [{H_y}(k)+G_c(k)]
 }.
 \label{eq:AFMbranches}
\end{align}
Because $G_s$ is odd in $k$, each dispersion branch is nonreciprocal.

\subsection{Standing-wave construction and transverse quantization}

Lateral confinement in a finite-width waveguide requires a
superposition of the $+k$ and $-k$ transverse Fourier components. For a given dynamic component, we
write
\begin{equation}
 m_{\ell j}(x)
 =
 u_{\ell j}^{(+)}e^{\ii kx}
 +
 u_{\ell j}^{(-)}e^{-\ii kx},
 \label{eq:superposition}
\end{equation}
where $j\in\{x,y\}$ and
$u_{\ell j}^{(+)}$ and $u_{\ell j}^{(-)}$ are the complex amplitudes
of the $+k$ and $-k$ Fourier components, respectively.

The allowed values $k=k_n$ are determined by lateral confinement. In
the calculations discussed in the main text, they are extracted from
the transverse COMSOL eigenmode profiles of the coupled two-stripe
system. Thus, the present model treats $k_n$ as an externally supplied
quantized wave number and focuses on the frequency associated with that
transverse spatial scale.

For the SFM configuration, Eq.~\eqref{eq:FMreciprocal} guarantees that
the counterpropagating $+k$ and $-k$ components belonging to the same branch
have exactly the same frequency and can therefore combine into time-harmonic
standing modes across the waveguide width. Because $C(-k)=C(k)$ and
$S(-k)=-S(k)$, the even coupling preserves parity whereas the odd coupling
transforms cosine and sine parts into each other. Introducing cosine and sine
amplitudes through the combinations of $u^{(+)}$ and $u^{(-)}$, and eliminating
the amplitudes of opposite parity, gives
\begin{equation}
 (\Omega^2-{H_x}{H_y})^2
 -G_c^2({H_x}+{H_y})^2
 +4G_c^2\Omega^2=0.
 \label{eq:standingFMchar}
\end{equation}
Equation~\eqref{eq:standingFMchar} is identical to
Eq.~\eqref{eq:FMquartic}. Therefore, transverse quantization changes
the allowed wave numbers but not the functional form of the SFM bilayer
dispersion.

The corresponding discrete-mode frequencies are obtained by setting
$k=k_n$ in Eqs.~\eqref{eq:FMbranchA} and \eqref{eq:FMbranches}:
\begin{equation}
\begin{aligned}
 f_{n,{\mathrm{A}/\mathrm{O}}}^{ \mathrm{SFM}}
 &=
 {\nu}
 \Bigl\{
 {H_{x,n}}{H_{y,n}}-2G_{c,n}^{2}
 \\[-1mm]
 &\qquad\pm
 G_{c,n}
 \sqrt{
 ({H_{x,n}}-{H_{y,n}})^2+4G_{c,n}^{2}
 }
 \Bigr\}^{1/2}.
\end{aligned}
 \label{eq:FMdiscrete}
\end{equation}
Here $f_{n,\mathrm{A}/\mathrm{O}}$ denotes the ordinary frequency in
hertz and should not be confused with the dimensionless dipolar function
$F(k)$. The upper sign
corresponds to the A mode and the lower sign to the O mode.
The quantities entering Eq.~\eqref{eq:FMdiscrete} are
\begin{align}
 {H_{x,n}}
 &=
 \Ms[Dk_n^2+1-F_n],\label{eq:sm-H1-sampled}
 \\
 {H_{y,n}}
 &=
 \Ms[Dk_n^2+F_n],\label{eq:sm-H2-sampled}
 \\
F_n
 &=
 \frac{1-e^{-k_nh}}{k_nh},\label{eq:sm-fn-sampled}
 \\
 G_{c,n}
 &=
 \Ms C_n,
 \qquad
 C_n=
 \frac{2\sinh^2(k_nh/2)}{k_nh}
 e^{-k_n(h+d)}.
 \label{eq:discrete_defs}
\end{align}
Equation~\eqref{eq:FMdiscrete} is obtained within the mode-by-mode
bilayer approximation by sampling the exact infinite-bilayer dispersion at
the confined wave number $k_n$; coupling between different transverse mode
orders is not included explicitly.

The SAF configuration is qualitatively different. From
Eqs.~\eqref{eq:AFMbranchA} and \eqref{eq:AFMbranches},
\begin{equation}
 \Omega_{\mathrm{A}/\mathrm{O}}^{\mathrm{SAF}}(k)
 \neq
 \Omega_{\mathrm{A}/\mathrm{O}}^{\mathrm{SAF}}(-k)
 \qquad
 (G_s\neq0),
 \label{eq:AFMnonrec}
\end{equation}
Thus, in the SAF configuration the $+k_n$ and $-k_n$ components of a
given branch generally have different frequencies and cannot form a pure
standing wave across the stripe width at a single frequency. The actual
confined SAF eigenmodes therefore need not have purely sine- or cosine-like
transverse profiles and can involve mixing of different transverse symmetries.

Direct sampling of the infinite-bilayer branches at $k=\pm k_n$ gives
\begin{align}
 f_{n,\mathrm{A}}^{\mathrm{SAF}}(\eta)
 &=
 {\nu}
 \Bigl[
 -\eta G_{c,n}
 \nonumber\\[-1mm]
 &\qquad+
 \sqrt{
 ({H_{x,n}}-G_{c,n})
 ({H_{y,n}}-G_{c,n})
 }
 \Bigr],\label{eq:AFMpmk-A}
 \\
 f_{n,\mathrm{O}}^{\mathrm{SAF}}(\eta)
 &=
 {\nu}
 \Bigl[
 \eta G_{c,n}
 \nonumber\\[-1mm]
 &\qquad+
 \sqrt{
 ({H_{x,n}}+G_{c,n})
 ({H_{y,n}}+G_{c,n})
 }
 \Bigr],
 \label{eq:AFMpmk-O}
\end{align}
where
\begin{equation}
 \eta=+1\quad\text{for }+k_n,
 \qquad
 \eta=-1\quad\text{for }-k_n.
\end{equation}
These expressions are obtained by directly sampling the
infinite-bilayer dispersion at $+k_n$ and $-k_n$. They describe the two
corresponding infinite-bilayer solutions and should not be interpreted
as exact standing-mode frequencies of a finite-width SAF waveguide.

A simple standing-wave approximation is obtained by discarding the odd
contribution $G_s$. Equivalently, one retains only the part of the
interlayer dipolar interaction that is even under $k\rightarrow-k$.
This restores the degeneracy of the $+k_n$ and $-k_n$ components and
allows them to be combined into standing waves. The resulting
frequencies are
\begin{equation}
 f_{n,{\mathrm{A}/\mathrm{O}}}^{\mathrm{SAF,sym}} =
 {\nu}
 \sqrt{
 ({H_{x,n}}\mp G_{c,n})
 ({H_{y,n}}\mp G_{c,n})
 }.
\label{eq:sm-AFMsym}
\end{equation}
Here, the upper choice of the $\mp$ signs corresponds to the A mode and the lower choice to the O mode.
The superscript $\mathrm{sym}$ denotes this symmetrized standing-wave
approximation in which the odd coupling $G_s$ is neglected.

The approximation removes the odd, nonreciprocal part of the
infinite-bilayer dipolar interaction while retaining the even dipolar coupling
$G_c$. In a finite-width system, the neglected odd interaction can
produce mixing between transverse profiles of different symmetry.
Therefore, the symmetrized result is expected to be most accurate when
such mode mixing is weak compared with the separation between the
relevant confined modes.

\section{Micromagnetic validation of FEM eigenfrequencies}
\label{sec:sm-fem-mumax-validation}

\begin{figure}[!t]
\centering
\makebox[\columnwidth][l]{\phantom{\large (a)}\hspace{0.6em}\raisebox{-0.25\height}{\includegraphics[width=0.08\textwidth]{Pic/icon_AFM.png}}\hspace{0.35em}$200\times20~\mathrm{nm}^2$}\\[2pt]
\includegraphics[width=1.0\columnwidth]{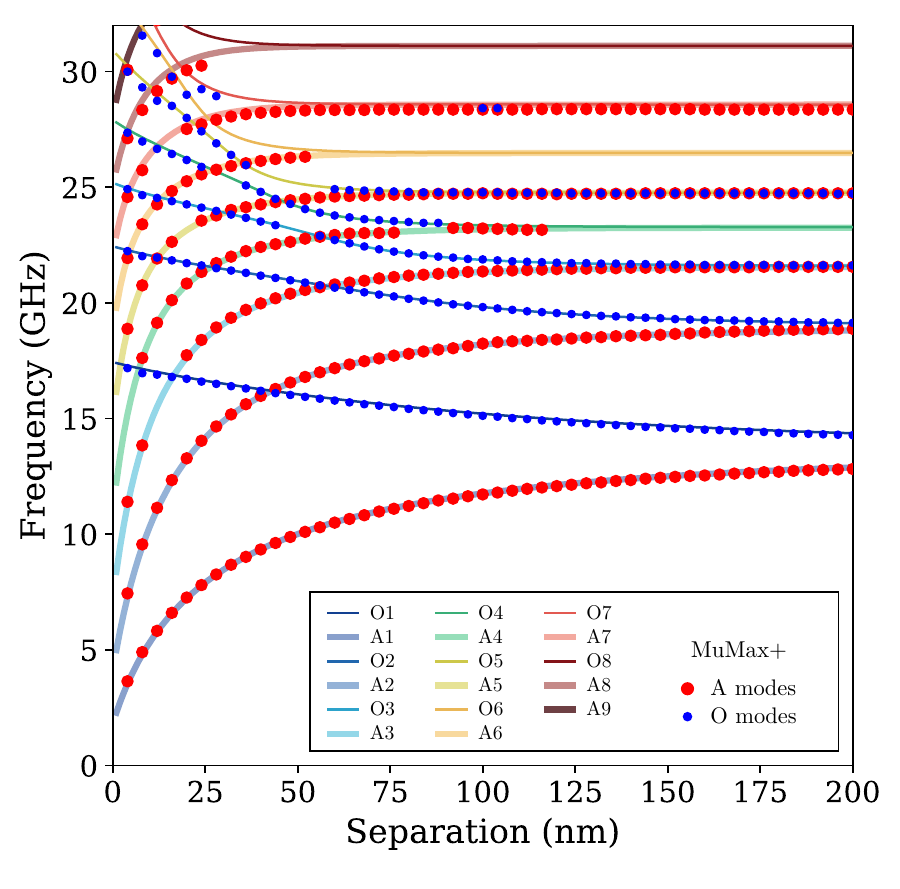}
\caption{SAF spin-wave eigenfrequencies obtained with COMSOL
(continuous curves) and MuMax+ (symbols) as a function of spacer thickness
$d$. Red and blue symbols denote the A and O modes, respectively. Missing
symbols indicate micromagnetic spectral peaks that could not be identified
reliably.}
\label{fig:sm-fem-mumax-validation}
\end{figure}

We independently validate the FEM eigenfrequencies by comparing the
COMSOL results with frequencies extracted from time-domain micromagnetic
simulations performed with MuMax+. Figure~\ref{fig:sm-fem-mumax-validation}
shows the comparison for the SAF configuration as a function of the
surface-to-surface spacer thickness $d$.

The COMSOL calculation uses a translationally invariant two-dimensional
cross section at $k_z=0$, whereas the MuMax+ calculation uses an explicit
three-dimensional domain. Throughout, the dimensions, cell sizes, and mesh counts are specified in the $(x,y,z)$ order. 
In MuMax+ we simulate two
$200\times20\times4000~\mathrm{nm}^3$ CoFeB stripes, which are sufficiently
long for their central region to approximate the translationally invariant
waveguide. The system is excited by a $50$-mT sinc pulse 
 applied along the oblique $(0,1,1)$ direction.  The cell size is
$6.25\times4\times7.8125~\mathrm{nm}^3$, corresponding to a
$32\times5\times512$ mesh for each stripe. 
For the modes considered, the dynamic
magnetization profiles are expected to become more uniform
across the thickness as the stripes become thinner, reducing
the number of cells needed to resolve their variation
in this direction. To verify that the extracted mode frequencies
are insensitive to the excitation bandwidth, additional
MuMax+ simulations were performed with a cutoff frequency
of 50~GHz for stripe separations up to 100~nm.
No appreciable changes in the mode frequencies were observed,
and the results remained in good agreement with the FEM
calculations.
Simulations are also carried out for thinner stripes with a thickness of $5~\mathrm{nm}$, leading to only one computational cell along the $y$ axis for each stripe. Both systems exhibit very similar behavior. The total simulation time is
$50$~ns with a $5$-ps time step.

The MuMax+ frequencies closely follow the FEM branches, particularly
below approximately $25$~GHz, and remain in good agreement at higher
frequencies whenever a spectral peak can be identified. Gaps in the symbol
sequences occur when a mode is too weakly excited or when its Fourier peak
cannot be resolved reliably; the same peak may reappear as $d$ changes.
This agreement provides an independent micromagnetic validation of the FEM
eigenfrequency calculations.

\section{Micromagnetic switching mechanism}
\label{sec:sm-switching}
\begin{figure}[!hbt]
    \centering
    \includegraphics[width=0.8\linewidth]{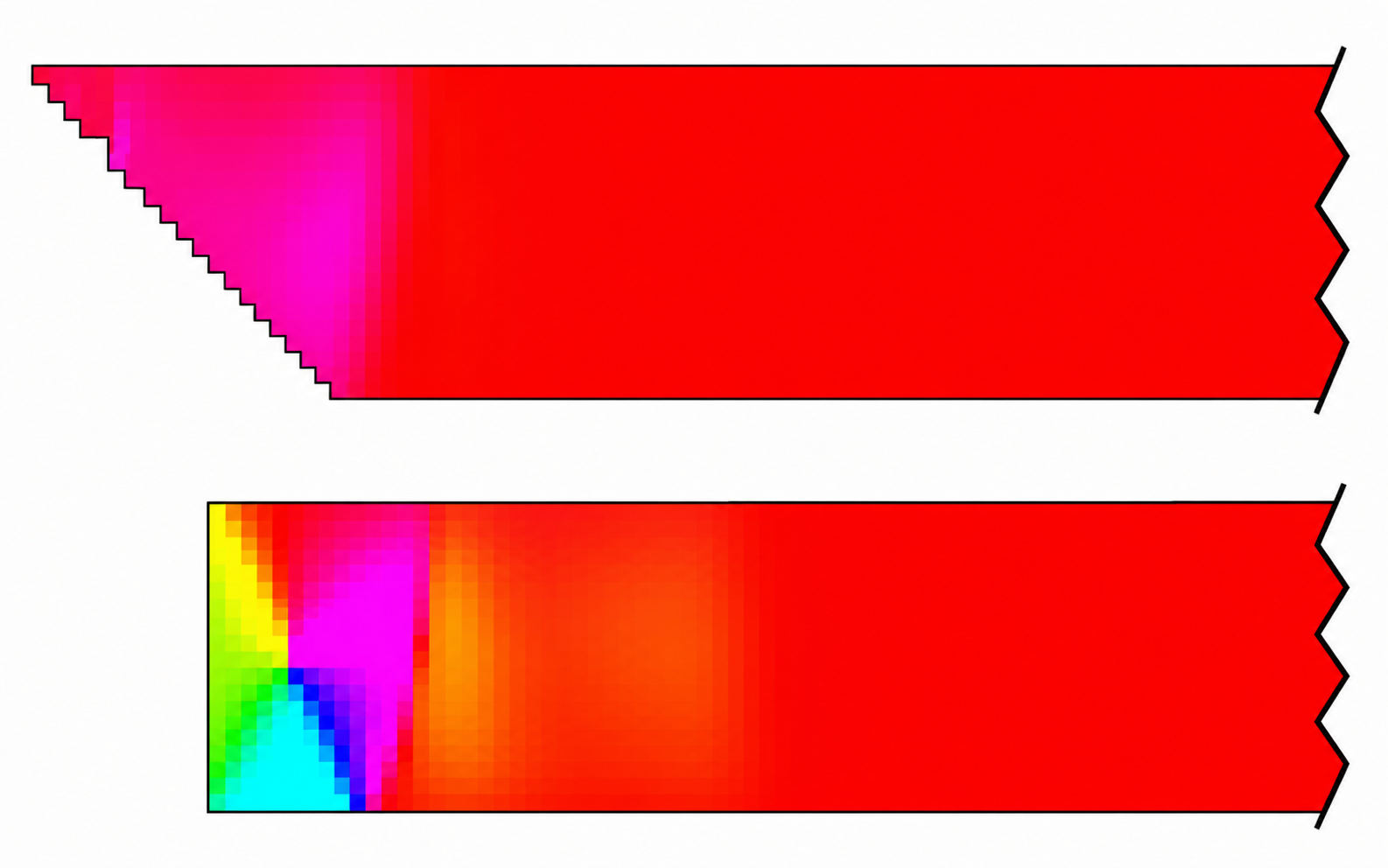}
    \caption{Magnetization near the two stripe terminations at
$B_{z}=-43$~mT, immediately before reversal of the stripe
with the perpendicular termination, as shown in Fig.~\ref{fig:hyster} in the manuscript.
A vortex-like structure is visible at the perpendicular termination,
whereas the magnetization is predominantly canted at the oblique
termination.}
    \label{fig:terminations}
\end{figure}
In the simulations, both stripes are initially assigned a uniform
magnetization along their long axes, producing magnetostatic surface charges,
$\sigma_m=\mathbf{M}\cdot\mathbf{n}$, at the stripe ends. At a perpendicular
termination, the larger surface-charge density favors the formation of a
small flux-closure (Landau-like) domain during relaxation. As the reverse
field increases, this domain develops into a vortex-like structure that
propagates into the stripe once a critical field is reached, thereby
initiating magnetization reversal. At an oblique termination, the reduced
local surface-charge density instead produces mainly a gradual canting of
the magnetization, with no comparable vortex formation at the same field.
Reversal is therefore delayed, and the magnitude of the
switching field is increased. The
difference between the two switching fields creates the SAF plateaus in the
hysteresis loop shown in Fig.~\ref{fig:hyster}
of the main manuscript.

Figure~\ref{fig:terminations} shows the magnetization immediately before
reversal at $B_{z}=-43$~mT. A vortex-like state is visible
at the perpendicular termination, whereas the magnetization at the oblique
termination is mainly canted. Analogous structures appear during reversal
for the opposite field polarity, $B_{z}=43$~mT.

\section{Acoustic--optical mode splitting}
\label{sec:sm-splitting}

We now use the dynamical matrices derived in
Sec.~\ref{sec:sm-bilayer-model} to construct a simplified standing-wave
description of the A--O mode splitting. Specifically, we neglect the odd-in-$k$ coupling
$G_s$, while retaining the even interlayer dipolar coupling $G_c$.
As discussed in Sec.~\ref{sec:sm-bilayer-model}, this removes the nonreciprocal contribution,
restores the degeneracy of the $+k_n$ and $-k_n$ components, and
allows them to be combined into standing modes.

For the SFM configuration, we start from the dynamical matrix in
Eq.~\eqref{eq:FMmatrix}. With $G_s=0$, the out-of-plane component follows
the A/O symmetry defined in Eq.~\eqref{eq:ao}. In the SFM configuration,
the in-plane component has the same interlayer parity, $m_{2x}=\pm m_{1x}$,
with the upper sign for A and the lower sign for O. Using these phase
relations in Eq.~\eqref{eq:FMmatrix} reduces the $4\times4$ system to
\begin{align}
\ii\Omega m_x
-
({H_y}\mp G_c)m_y
&=0,
\label{eq:III-SFM-reduced-1}
\\
({H_x}\pm G_c)m_x
+
\ii\Omega m_y
&=0.
\label{eq:III-SFM-reduced-2}
\end{align}
Setting the determinant of
Eqs.~\eqref{eq:III-SFM-reduced-1} and
\eqref{eq:III-SFM-reduced-2} to zero gives
\begin{equation}
\Omega_{\mathrm{A/O}}^2
=
({H_x}\pm G_c)({H_y}\mp G_c).
\label{eq:III-SFM-Omega}
\end{equation}
Evaluating this expression at the confined wave number $k_n$ yields
\begin{equation}
f_{n,\mathrm{A/O}}^{\mathrm{SFM}}
=
{\nu}
\sqrt{
({H_{x,n}}\pm G_{c,n})
({H_{y,n}}\mp G_{c,n})
}.
\label{eq:III-sfm-roots}
\end{equation}

For the SAF configuration, we proceed analogously from the dynamical
matrix in Eq.~\eqref{eq:AFMmatrix}. The A/O definition in
Eq.~\eqref{eq:ao} again fixes the interlayer parity of $m_y$. Because the
equilibrium magnetizations of the two layers are antiparallel, the in-plane
component has the opposite interlayer parity, $m_{2x}=\mp m_{1x}$, with the
upper sign for A and the lower sign for O. Setting $G_s=0$ in
Eq.~\eqref{eq:AFMmatrix} and using these phase relations gives
\begin{align}
\ii\Omega m_x
-
({H_y}\mp G_c)m_y
&=0,
\label{eq:III-SAF-reduced-1}
\\
({H_x}\mp G_c)m_x
+
\ii\Omega m_y
&=0.
\label{eq:III-SAF-reduced-2}
\end{align}
Hence,
\begin{equation}
\Omega_{\mathrm{A/O}}^2
=
({H_x}\mp G_c)({H_y}\mp G_c),
\label{eq:III-SAF-Omega}
\end{equation}
and, after evaluating the fields at $k_n$,
\begin{equation}
f_{n,\mathrm{A/O}}^{\mathrm{SAF}}
=
{\nu}
\sqrt{
({H_{x,n}}\mp G_{c,n})
({H_{y,n}}\mp G_{c,n})
}.
\label{eq:III-saf-roots}
\end{equation}

In Eqs.~\eqref{eq:III-sfm-roots} and
\eqref{eq:III-saf-roots}, the upper signs correspond to the A mode
and the lower signs to the O mode.

\subsection{Nearly common maximum of the SAF splitting in the width sweep}
\label{sec:sm-saf-width-maximum}

The same analytical description explains why different SAF mode
pairs reach nearly the same maximum A--O splitting in a width sweep even
though the maxima occur at different waveguide widths.

To see this, we treat the transverse wave number as a continuous
variable $k$ in Eq.~\eqref{eq:III-saf-roots}. At fixed magnetic-layer
thickness $h$ and spacer thickness $d$, the SAF splitting is
\begin{equation}
\begin{aligned}
\Delta f^{\mathrm{SAF}}(k)
={}&
{\nu}\Big[
\sqrt{({H_x}+G_c)({H_y}+G_c)}
\\
&\quad-
\sqrt{({H_x}-G_c)({H_y}-G_c)}
\Big],
\end{aligned}
\label{eq:III-saf-gap-k}
\end{equation}
where ${H_x}={H_x}(k)$, ${H_y}={H_y}(k)$, and $G_c=G_c(k)$ are evaluated
using the same expressions as above with $k_n$ replaced by $k$.

For fixed $h$ and $d$, Eq.~\eqref{eq:III-saf-gap-k} therefore
defines a single splitting function of the transverse wave number. Its maximum satisfies
\begin{equation}
\frac{\mathrm d\Delta f^{\mathrm{SAF}}(k)}
     {\mathrm dk}=0.
\label{eq:III-saf-stationary}
\end{equation}
For $h=20$~nm and $d=2$~nm, using
$\Ms=1.3\times10^6$~A/m,
$A_{\mathrm{ex}}=20$~pJ/m, and
$|\gamma|=176\times10^9$~rad\,s$^{-1}$\,T$^{-1}$,
numerical maximization gives
\begin{equation}
\begin{aligned}
k_{\max}
&\simeq0.0386~\mathrm{nm}^{-1},
\\
\Delta f_{\max}^{\mathrm{SAF}}
&\simeq17.3~\mathrm{GHz}.
\end{aligned}
\label{eq:III-saf-maximum}
\end{equation}

The nearly common peak height then follows from the confinement
relation between transverse wave number and waveguide width. Each mode
pair has its own effective wave number $k_n(w)$, but all mode pairs
sample the same function $\Delta f^{\mathrm{SAF}}(k)$. A particular
mode pair therefore reaches its largest splitting when
\begin{equation}
k_n(w)\simeq k_{\max}.
\end{equation}
Different transverse modes reach this condition at different
waveguide widths, while their peak splittings are nearly equal because
they correspond to approximately the same value of $k$.

This result provides a simple interpretation of the nearly common
peak height in the inset of Fig.~\ref{fig: spectra-width}(d). The analytical
model determines the characteristic $k_{\max}$ and the corresponding
maximum splitting, whereas the waveguide width at which a particular
mode reaches this point additionally depends on its confinement
relation $k_n(w)$. Mode-dependent changes of the transverse profiles
and contributions neglected in the symmetrized standing-wave
approximation can lead to deviations from an exactly common peak
height.

\subsection{Suppression of the SFM A--O splitting}
\label{sec:sm-sfm-cancellation}

The different splitting behavior of the SFM and SAF configurations
follows directly from Eqs.~\eqref{eq:III-sfm-roots} and
\eqref{eq:III-saf-roots}. Subtracting the squared A and O frequencies gives
\begin{align}
\left(f_{n,\mathrm A}^{\mathrm{SFM}}\right)^2
-
\left(f_{n,\mathrm O}^{\mathrm{SFM}}\right)^2
&=
2{\nu^2}G_{c,n}({H_{y,n}}-{H_{x,n}}),
\label{eq:III-sfm-difference}
\\
\left(f_{n,\mathrm O}^{\mathrm{SAF}}\right)^2
-
\left(f_{n,\mathrm A}^{\mathrm{SAF}}\right)^2
&=
2{\nu^2}G_{c,n}({H_{x,n}}+{H_{y,n}}).
\label{eq:III-saf-difference}
\end{align}
Thus, in SFM the A--O splitting is controlled by the difference
between the two restoring fields, whereas in SAF it is controlled by
their sum.

Using the definitions introduced in {Sec.~\ref{sec:sm-bilayer-model}},
\begin{align}
{H_{x,n}}
&=
\Ms\left(Dk_n^2+1-F_n\right),
\nonumber\\
{H_{y,n}}
&=
\Ms\left(Dk_n^2+F_n\right),
\nonumber\\
G_{c,n}
&=
\Ms C_n,
\label{eq:III-fields}
\end{align}
we obtain
\begin{align}
{H_{y,n}}-{H_{x,n}}
&=
\Ms(2F_n-1),
\label{eq:III-Hdifference}
\\
{H_{x,n}}+{H_{y,n}}
&=
\Ms(1+2Dk_n^2).
\label{eq:III-Hsum}
\end{align}

Equations~\eqref{eq:III-Hdifference} and \eqref{eq:III-Hsum}
make the contrast between the two magnetic configurations explicit.
For SFM, the restoring-field difference can vanish at a finite wave
number when
\begin{equation}
F_n=\frac{1}{2}.
\label{eq:III-Fhalf}
\end{equation}
In contrast, for SAF
\begin{equation}
{H_{x,n}}+{H_{y,n}}
=
\Ms(1+2Dk_n^2)>0,
\label{eq:III-Hsum-positive}
\end{equation}
because $D>0$ and $k_n^2\geq0$. The restoring-field sum therefore
cannot vanish for any finite $k_n$, and the SAF configuration has no
counterpart of the SFM cancellation mechanism as long as $G_{c,n}$ remains
finite.

Within the mode-by-mode bilayer approximation,
\begin{equation}
F_n=
\frac{1-e^{-k_nh}}{k_nh},
\qquad
C_n=
\frac{(1-e^{-k_nh})^2}{2k_nh}e^{-k_nd}.
\label{eq:III-kernels}
\end{equation}
The SFM cancellation condition in Eq.~\eqref{eq:III-Fhalf} therefore
becomes
\begin{equation}
\frac{1-e^{-k_nh}}{k_nh}
=
\frac{1}{2},
\qquad
k_nh\simeq1.594.
\label{eq:III-cancellation}
\end{equation}

At this point ${H_{x,n}}={H_{y,n}}=H$, and
Eq.~\eqref{eq:III-sfm-roots} gives
\begin{equation}
f_{n,\mathrm A}^{\mathrm{SFM}}
=
f_{n,\mathrm O}^{\mathrm{SFM}}
=
{\nu}\sqrt{H^2-G_{c,n}^2}.
\label{eq:III-degenerate}
\end{equation}
Thus, within the symmetrized approximation, the A--O frequency
separation vanishes although the interlayer dipolar coupling remains
finite. The coupling shifts both frequencies by the same amount rather
than separating them.

For the same restoring fields, the SAF splitting does not vanish.
Setting ${H_{x,n}}={H_{y,n}}=H$ in Eq.~\eqref{eq:III-saf-roots} gives
\begin{equation}
\Delta f_n^{\mathrm{SAF}}
=
2{\nu}|G_{c,n}|.
\label{eq:III-SAF-at-equal-fields}
\end{equation}
The SAF splitting can nevertheless decrease and eventually vanish when
the interlayer coupling itself tends to zero,
$G_{c,n}\rightarrow0$, for example for sufficiently large spacer
thickness. This is physically distinct from the SFM cancellation,
where the splitting can vanish while $G_{c,n}$ remains finite.

The SFM cancellation is governed by the dimensionless transverse
wave number $k_nh$, whereas the spacer thickness $d$ controls the coupling
magnitude through $C_n$. Because confinement makes $k_n$ width dependent,
changing either the waveguide width or the magnetic-layer thickness can
bring a particular transverse mode close to the condition in
Eq.~\eqref{eq:III-cancellation} without suppressing the interlayer dipolar
interaction itself.

The analysis above is intended for thin waveguides, $h\ll w$, and
for the low-frequency part of the spectrum considered here. In this regime,
the relevant modes remain in the lowest thickness mode, so the approximation
of a nearly uniform dynamic magnetization across the magnetic-layer thickness,
used in Sec.~\ref{sec:sm-bilayer-model}, is appropriate. For thicker
waveguides or higher frequencies, additional perpendicular standing modes
may become relevant and the model must be extended accordingly.

The exact degeneracy in Eq.~\eqref{eq:III-degenerate} is, however, a
property of the symmetrized approximation. The full SFM bilayer
solution derived in Sec.~\ref{sec:sm-bilayer-model} retains the odd mutual-field contribution
and the associated higher-order coupling terms. At
${H_{x,n}}={H_{y,n}}=H$ it gives
\begin{equation}
{f_{n,\mathrm{A/O}}^{\mathrm{SFM}}}
=
{\nu}
\left\{
H,\,
\sqrt{H^2-4G_{c,n}^2}
\right\},
\label{eq:III-full-SFM-equal-fields}
\end{equation}
provided $H>2|G_{c,n}|$. The corresponding residual splitting is
\begin{equation}
\begin{aligned}
\Delta f_n^{\mathrm{SFM}}
&=
{\nu}
\left[
H-\sqrt{H^2-4G_{c,n}^2}
\right]
\\
&\simeq
2{\nu}
\frac{G_{c,n}^2}{H},
\qquad |G_{c,n}|\ll H .
\end{aligned}
\label{eq:III-residual-gap}
\end{equation}
Thus, the full bilayer model retains a residual gap that is
second order in $G_{c,n}$, whereas the symmetrized approximation predicts
exact degeneracy. The condition
$k_nh\simeq1.594$ should therefore be interpreted as the point at which
the leading SFM splitting is suppressed, rather than as an exact
degeneracy condition for the complete finite-width system.

\clearpage
\onecolumngrid
\vspace*{1.5\baselineskip}

\section{\texorpdfstring{SAF spin-wave spectrum for a $200\times20~\mathrm{nm}^2$ cross section}{SAF spin-wave spectrum for a 200 x 20 nm2 cross section}}
\label{sec:sm-saf-separation-20nm}

\begin{figure}[!ht]
\centering
\setlength{\tabcolsep}{2pt}
\begin{tabular}{@{}cc@{}}
\makebox[0.47\textwidth][l]{\large (a)\hspace{0.6em}\raisebox{-0.25\height}{\includegraphics[width=0.08\textwidth]{Pic/icon_AFM.png}}\hspace{0.35em}$200\times20~\mathrm{nm}^2$}
&
\makebox[0.47\textwidth][l]{\large (b)\hspace{0.6em}\raisebox{-0.25\height}{\includegraphics[width=0.08\textwidth]{Pic/icon_AFM.png}}\hspace{0.35em}$200\times20~\mathrm{nm}^2$}
\\[2pt]
\includegraphics[page=1,width=0.47\textwidth]{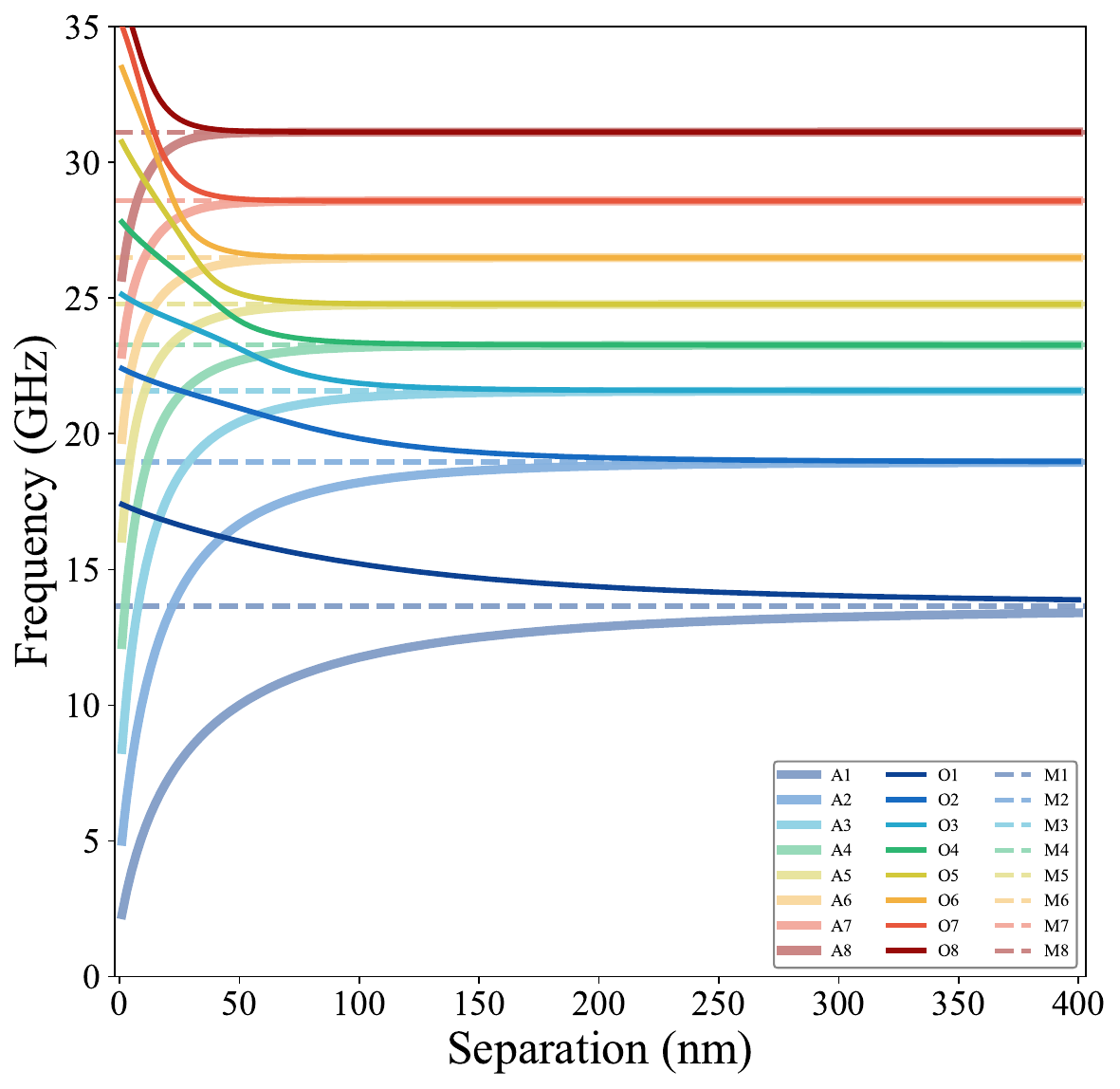}
&
\includegraphics[page=1,width=0.47\textwidth]{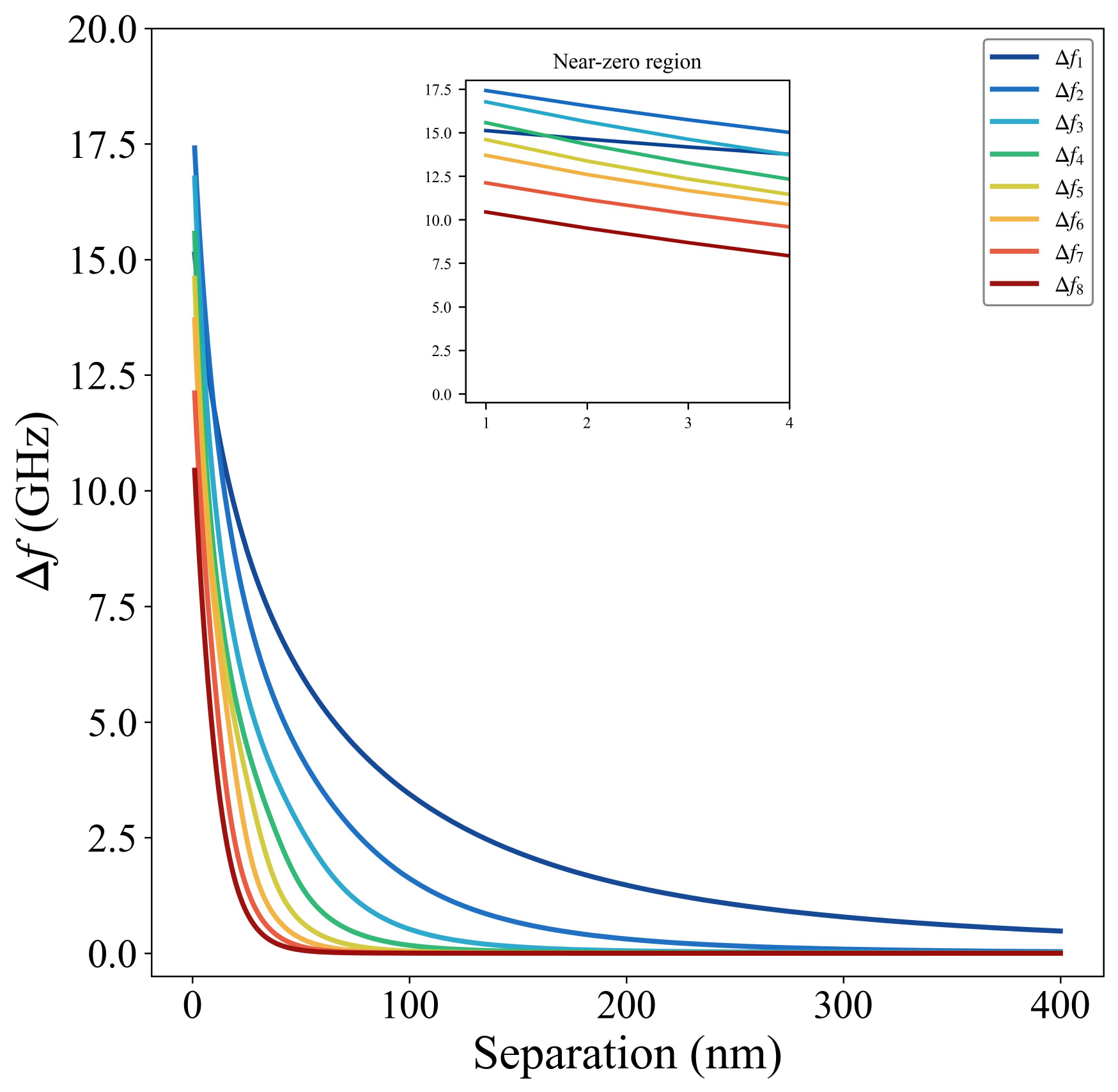}
\end{tabular}
\caption{Separation-dependent SW spectra for the SAF configuration of two CoFeB stripes with $w=200$~nm and $h=20$~nm at zero applied field and zero longitudinal wave number. (a) SW eigenfrequencies versus surface-to-surface spacer thickness $d$. Dashed horizontal lines indicate the isolated-stripe frequencies of modes M1--M8. (b) Corresponding A--O frequency splittings, $\Delta f_n=|\operatorname{Re}f_{n,\mathrm{A}}-\operatorname{Re}f_{n,\mathrm{O}}|$, for the first eight mode pairs. The inset enlarges the small-separation region.}
\label{fig: sm-saf-separation-20nm}
\end{figure}

Figure~\ref{fig: sm-saf-separation-20nm}(a) shows the SAF counterpart
of the separation-dependent SFM spectrum presented in the main manuscript.
The two stripes in the SAF configuration have identical $200\times20~\mathrm{nm}^2$ cross sections and 
antiparallel equilibrium magnetizations along the stripe axis.
The applied field and longitudinal wave number are both zero. 
The surface-to-surface spacer
thickness $d$ controls the strength of the dynamic dipolar interaction
between the stripes. As $d$ increases, the A and O branches approach the
isolated-stripe frequencies. Figure~\ref{fig: sm-saf-separation-20nm}(b)
shows the corresponding frequency splitting and provides the SAF reference
for the SFM/SAF comparison in the main text. The plotted frequency
difference characterizes the spectral separation of the branches; by itself,
it is not a measure of their excitation intensity.

\section{Single-stripe mode profiles for two thicknesses}
\label{sec:sm-singlelayer-profiles-5-20}
\begin{figure}[!ht]
\centering
\includegraphics[width=0.98\textwidth]{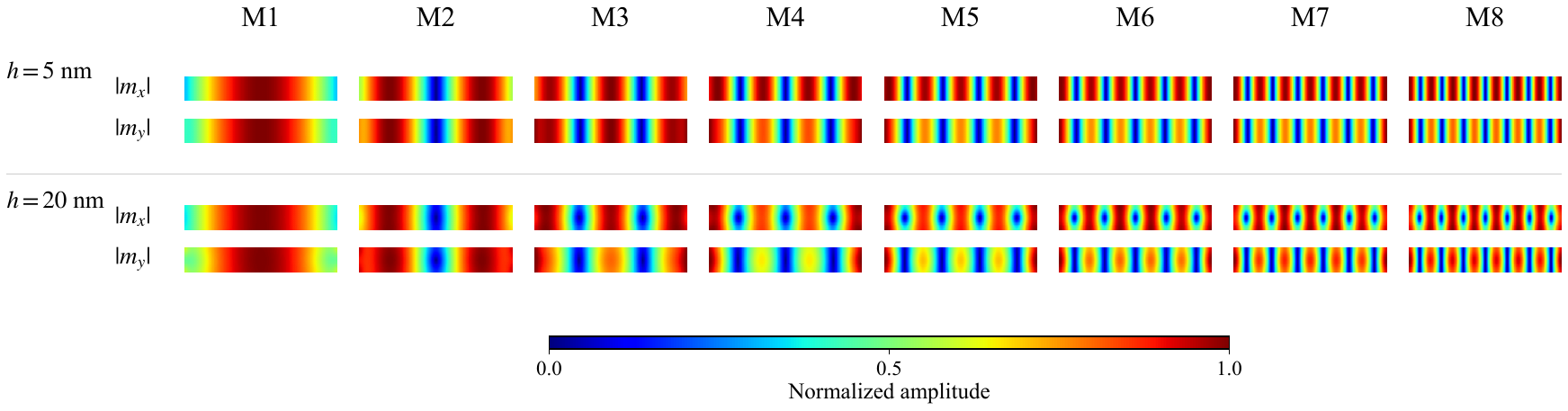}
\caption{Spatial distributions of $|m_x|$ and $|m_y|$ for modes M1--M8 of an isolated CoFeB stripe with $w=200$~nm and thickness $h=5$~nm (upper group) or $h=20$~nm (lower group). Each component of each mode is normalized independently to its own maximum. The color scale therefore compares spatial profiles rather than absolute amplitudes or the relative weights of $m_x$ and $m_y$. The cross sections are shown with the same schematic aspect ratio to facilitate comparison and are not drawn to scale.}
\label{fig:sm-singlelayer-profiles-5-20}
\end{figure}

Figure~\ref{fig:sm-singlelayer-profiles-5-20} compares the amplitudes of the first eight SW eigenmodes of an isolated CoFeB stripe with width $w=200$~nm for thicknesses $h=5$ and $20$~nm. For $h=5$~nm, the mode amplitudes are nearly uniform across the thickness. For $h=20$~nm, thickness-dependent variations become visible, particularly in the $m_x$ component of the higher-order modes. Thus, nonuniformity across the thickness can arise already in an isolated stripe and is not, by itself, evidence of interstripe coupling. Because the figure shows amplitudes only, it does not provide information about phase asymmetry.

\section{\texorpdfstring{Component-resolved FMR spectra for 5-nm-thick stripes}{Component-resolved FMR spectra for 5-nm-thick stripes}}
\label{sec:sm-fmr-spectra-5nm}
\begin{figure}[!ht]
\setlength{\columnwidth}{\textwidth}
\centering
\begin{tabular}{c}
\includegraphics[page=1,width=0.8\textwidth]{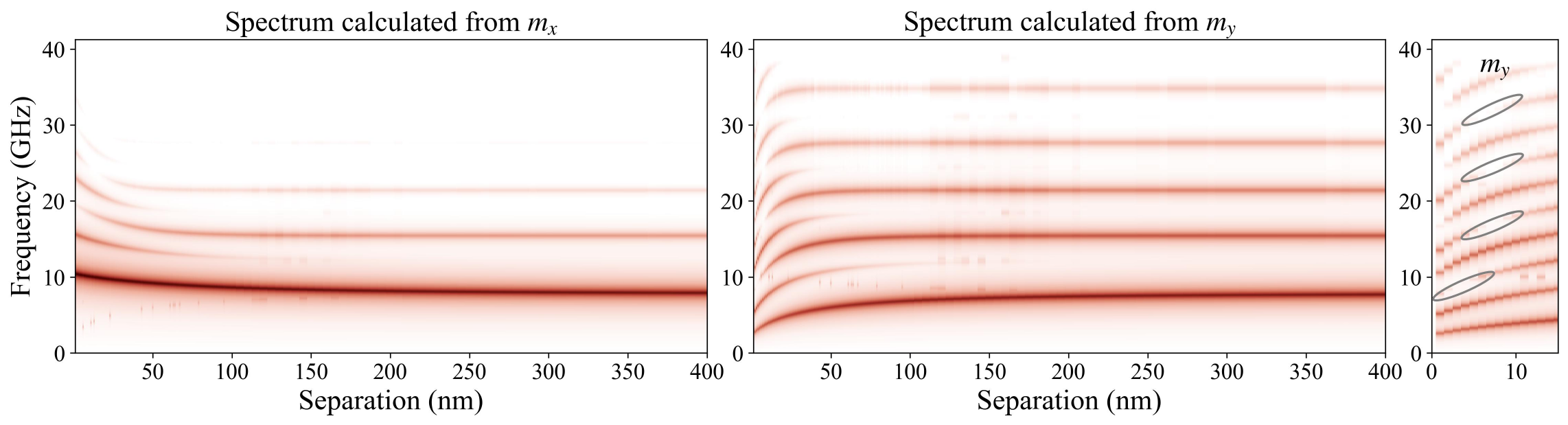} 
\put(-400,109){\large (a)}
\put(-400,80){\quad \quad \quad \quad \quad \quad  \quad $200 \times 5\,\mathrm{nm}^2$}
\put(-384,75){    \includegraphics[width=0.08\textwidth]{Pic/icon_AFM.png}}
\put(-210,109){\large (b)}
\\
\includegraphics[page=1,width=0.8\textwidth]{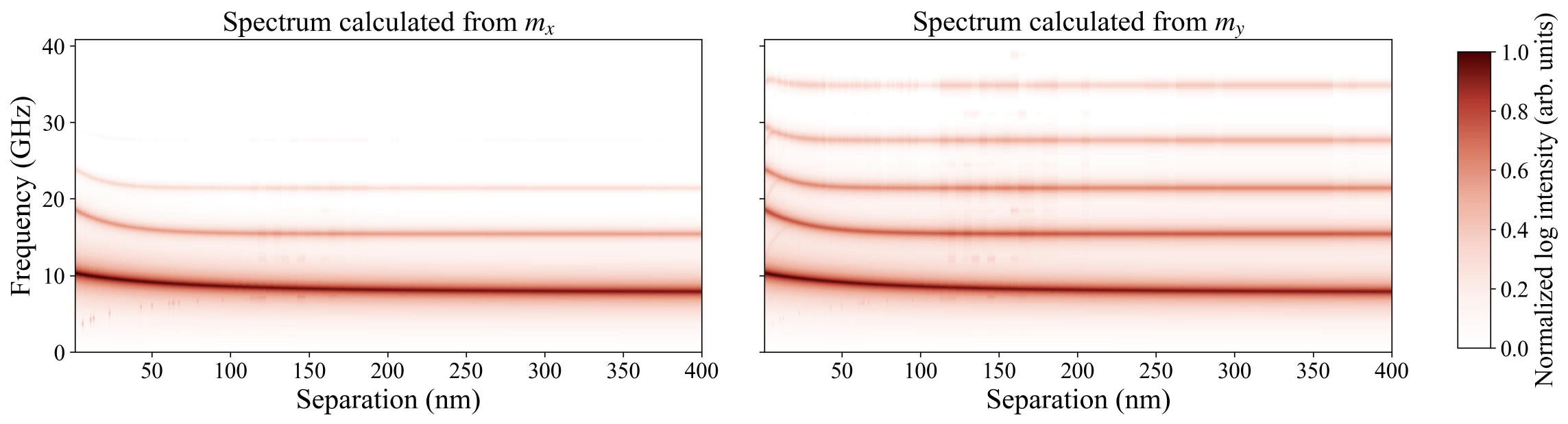} 
\put(-400,109){\large (c)}
\put(-400,81){\quad \quad \quad \quad \quad \quad  \quad $200 \times 5\,\mathrm{nm}^2$}
\put(-384,75){    \includegraphics[width=0.08\textwidth]{Pic/icon_FM.png}}
\put(-210,109){\large (d)}
\end{tabular}
\caption{
SW intensity spectra as a function of spacer thickness $d$, calculated from the spatially integrated dynamic magnetization components $m_x$ and $m_y$.
Panels (a) and (b) show the SAF configuration and panels (c) and (d) the SFM configuration; the first and second panels of each pair show the $m_x$ and $m_y$ responses, respectively.
The color scale represents the normalized logarithmic spectral intensity after subtraction of the zero-frequency background. For each configuration, the two component spectra are normalized to their common maximum over both components, all spacer thicknesses, and all frequencies. SAF and SFM are normalized independently; the color scales therefore permit comparison between components within each configuration, but not an absolute intensity comparison between the two configurations.
}
\label{fig: sm-fmr-spectra-5nm}
\end{figure}

Figure~\ref{fig: sm-fmr-spectra-5nm} shows the component-resolved intensity maps for two CoFeB stripes with $w=200$~nm and $h=5$~nm as a function of the surface-to-surface separation $d$. The SAF and SFM configurations are shown separately, with the $m_x$ and $m_y$ responses resolved in each case. 
The corresponding maps for $h=20$~nm are presented in the main text, Fig.~\ref{fig: fmr-spectra-20nm}.

The maps are calculated from the spatially integrated dynamic magnetization using the spectral construction described in the main manuscript. Within each magnetic configuration, the $m_x$ and $m_y$ maps share a common normalization, whereas the SAF and SFM data sets are normalized independently. The panels can therefore be used to compare the relative component responses within a given configuration, but not the absolute intensities between SAF and SFM. Mode symmetry and the features that emerge at small separation are discussed in the main manuscript.

\clearpage
\twocolumngrid

\section{Mode visibility and intensity variations in the FMR spectra}
\label{sec:sm-fmr-selection-rules}

\subsection{Integrated response and two selection mechanisms}

The FMR maps in Fig.~\ref{fig: fmr-spectra-20nm} of the main
manuscript and Fig.~\ref{fig: sm-fmr-spectra-5nm} are constructed from
FEM eigenmodes. For mode $n$ and dynamic magnetization component
$j=x,y$, we define its complex, spatially integrated amplitude as
\begin{align}
 \mathcal M_{j,n}(d)
 &=\mathcal M_{j,n}^{(1)}(d)+\mathcal M_{j,n}^{(2)}(d),\nonumber\\
 \mathcal M_{j,n}^{(\ell)}(d)
 &=\int_{S_\ell}m_j^{(n)}(\mathbf r;d)\,\mathrm dS,
 \label{eq:sm-fmr-complex-integrals}
\end{align}
where $\ell=1,2$ labels the stripes, $S_\ell$ is their cross section,
and $d$ is the spacer thickness. The weight assigned to this mode in
the calculated $j$-component spectrum is
\begin{equation}
 I_{j,n}(d)=|\mathcal M_{j,n}(d)|^2.
 \label{eq:sm-fmr-weight}
\end{equation}
In particular, the plotted spectral response is assembled from the
Lorentzian contributions
\begin{equation}
 S_j(f;d)=\sum_n I_{j,n}(d)
 \frac{\Gamma_n^2(d)}{[f-f_n(d)]^2+\Gamma_n^2(d)}.
 \label{eq:sm-fmr-spectrum}
\end{equation}
Thus $I_{j,n}$ determines the height of the $n$th Lorentzian before
normalization of the color maps. A mode with $I_{j,n}=0$ gives no line
in that polarization, even though its eigenfrequency exists. Here a
\emph{bright} line has an appreciable $I_{j,n}$, whereas a \emph{dark}
mode has $I_{j,n}=0$; a small but nonzero weight corresponds to a weak
line. These quantities characterize the intensity proxy used in the
numerical maps, not a calibrated microwave absorption power.

A small weight can result from two distinct cancellations. First,
oscillations with different complex phases in different parts of a
single stripe can give a small integral
$\mathcal M_{j,n}^{(\ell)}$. Second, the integrated contributions
from the two stripes may cancel each other. To show the latter
explicitly, let
$\mathcal M_{j,n}^{(\ell)}=a_{j,n,\ell}e^{\mathrm i\varphi_{j,n,\ell}}$,
where the amplitudes and phases depend on $d$. Equation~\eqref{eq:sm-fmr-weight}
then becomes
\begin{align}
 I_{j,n}={}&a_{j,n,1}^{2}+a_{j,n,2}^{2}\nonumber\\
 &+2a_{j,n,1}a_{j,n,2}\cos\Delta\varphi_{j,n},
 \label{eq:sm-fmr-layer-interference}\\[-1mm]
 \Delta\varphi_{j,n}={}&\varphi_{j,n,1}-\varphi_{j,n,2}.\nonumber
\end{align}
In particular, equal integrated amplitudes with a relative phase of
$\pi$ give $I_{j,n}=0$. This cancellation is distinct from a vanishing
integral within either stripe.

For the ideal SAF geometry, the two stripe
integrals add in the symmetry-allowed polarization and cancel
exactly in the forbidden one. Specifically, the contributions
from the two stripes are equal for $m_y$ and opposite for $m_x$
in A modes, while the reverse holds for O modes. These relations
follow from reflection symmetry and hold at any separation $d$.

\subsection{Magnetic symmetry and FMR selection rules}
\label{sec:sm-fmr-magnetic-symmetry}

The symmetry operations relevant to FMR must leave the \emph{static,
magnetized structure} unchanged: they transform both spatial positions
and the equilibrium magnetization vectors. We choose the origin at the
center of the spacer and midway across the stripe width. The $z$ axis
runs along the stripes, $x$ is the width direction, and $y$ is normal
to the layers (see Fig.~\ref{fig: geometry} of the main manuscript).
We consider identical stripes and a microwave field uniform over both
cross sections. A mode is called even or odd under a symmetry operation
when its complete vector profile, including the transformation of its
magnetization components, is unchanged or changes sign, respectively.

\emph{SFM.---}Both equilibrium magnetizations point along $+z$.
A rotation by $180^\circ$ about the $z$ axis through the chosen origin,
\begin{equation}
 C_{2z}:(x,y,z)\mapsto(-x,-y,z),
 \label{eq:sm-fmr-C2-operation}
\end{equation}
exchanges the stripes and maps the static SFM configuration onto itself.
This rotation reverses both transverse components of a uniform
microwave field. If $p_n=+1$ ($-1$) denotes an even (odd) eigenmode
under the \emph{full} $C_{2z}$ transformation, integration over the
symmetric sample gives
\begin{equation}
 \mathcal M_{j,n}=-p_n\mathcal M_{j,n},\qquad j=x,y.
 \label{eq:sm-fmr-C2-selection}
\end{equation}
Therefore $p_n=+1$ implies
$I_{x,n}=I_{y,n}=0$: these modes are \emph{strictly dark} for a
uniform transverse field. For $p_n=-1$ neither intensity is forced to
vanish by $C_{2z}$ symmetry; such modes are \emph{allowed}, but may be
weak or dark for an additional cancellation reason.

To connect this exact rule with the A/O labels, consider modes with
approximately even ($q=+1$) or odd ($q=-1$) width profiles. In SFM
both dynamic components are in phase between the stripes for A modes
($s=+1$) and out of phase for O modes ($s=-1$). The complete rotation
then has parity $p_n=-s q$. Consequently, the nominally width-even
A1, A3, $\ldots$ and width-odd O2, O4, $\ldots$ modes have $p_n=-1$,
while A2, A4, $\ldots$ and O1, O3, $\ldots$ have $p_n=+1$.
Thus A2, A4, $\ldots$ and O1, O3, $\ldots$ contribute \emph{zero}
to both ideal SFM FMR maps. In contrast, A1, A3, $\ldots$ and O2,
O4, $\ldots$ are not forbidden. The A1, A3, $\ldots$ lines are strong
because their contributions across the width and between the stripes
add. In an unmixed width-odd O2 or O4 profile, the integral within each
stripe vanishes; such a mode can therefore be dark \emph{despite being}
$C_{2z}$-allowed. A small admixture of a compatible width-even profile
can produce a faint line. The precise identity of a faint line in the
numerical SFM spectra cannot be established from its intensity alone.
The $C_{2z}$ rule remains exact for the ideal structure, whereas the
association with specific mode indices assumes the stated approximate
width parity.

\emph{SAF.---}The upper and lower equilibrium magnetizations point
in opposite $z$ directions. The operation preserving this static
configuration is reflection in the $xz$ plane at $y=0$, i.e., the
midplane of the spacer,
\begin{equation}
 \mathcal R_y:(x,y,z)\mapsto(x,-y,z).
 \label{eq:sm-fmr-Ry-operation}
\end{equation}
It exchanges the stripes. Because magnetization and magnetic field are
\emph{axial} vectors, the same reflection transforms their components as
\begin{equation}
 (m_x,m_y,m_z)\mapsto(-m_x,m_y,-m_z).
 \label{eq:sm-fmr-mirror-axial}
\end{equation}
Thus a static moment pointing along $+z$ in one stripe maps to a
moment pointing along $-z$ in the other: the full SAF configuration is
unchanged. The SFM rotation $C_{2z}$ would exchange these oppositely
magnetized stripes without reversing their $z$ components, so it is
\emph{not} a symmetry of the SAF equilibrium state.

Let $r_n=+1$ ($-1$) denote even (odd) parity of a SAF eigenmode under
$\mathcal R_y$. The integrated dynamic components satisfy
\begin{equation}
 \mathcal M_{x,n}=-r_n\mathcal M_{x,n},\qquad
 \mathcal M_{y,n}=r_n\mathcal M_{y,n}.
 \label{eq:sm-fmr-SAF-selection}
\end{equation}
These identities have an immediate implication for the calculated
intensities: $r_n=+1$ gives $I_{x,n}=0$, while $r_n=-1$ gives
$I_{y,n}=0$. By our definition of the A and O modes through the
interstripe phase of the physical out-of-plane component $m_y$,
$r_n=+1$ corresponds to A and $r_n=-1$ to O. Hence, \emph{all A modes
are symmetry-dark in the $m_x$ spectrum and allowed in the $m_y$
spectrum, whereas all O modes are dark in $m_y$ and allowed in $m_x$},
for the ideal SAF geometry and uniform field. Whether an allowed line
is intense is determined by the remaining spatial integral. This is
the precise origin of the polarization contrast in
Figs.~\ref{fig: fmr-spectra-20nm}(a) and
\ref{fig: fmr-spectra-20nm}(b).

Unlike $C_{2z}$, the SAF reflection $\mathcal R_y$ does not transform
$x$ into $-x$. Therefore it does not require either an even or an odd
width profile. The nonreciprocal, odd-in-$k_x$ interstripe dipolar
interaction can mix these profiles, as discussed below.

The symmetry-based selection rules remain exact for
identical stripes at any separation $d$: increasing $d$ does not break
the symmetry of the magnetized pair. As $d\to\infty$, however, the
interstripe dipolar coupling and the A--O frequency splitting vanish.
The degenerate modes can then be represented either by combinations
with definite A/O symmetry or by states localized in individual
stripes. Although a symmetry-adapted basis remains possible, the
individual A/O eigenvectors are no longer uniquely selected by their
frequencies. The total FMR weight of a degenerate mode subspace, for
consistently normalized modes, is independent of this choice of basis.
In a real structure, small differences between the stripes may exceed
the residual coupling at large separations and make the ideal
selection rules less apparent experimentally.

\subsection{SAF: weak branches and local intensity minima}

Within the symmetry-allowed family for each SAF polarization, a mode
can still be dark when its integrated transverse profile vanishes.
At large $d$, the nearly antisymmetric width profiles of A2, A4,
O2, O4, $\ldots$ approximately cancel upon integration over $x$.
When $d$ decreases, the nonreciprocal dipolar interaction changes the
amplitude and phase distributions across the stripe width. An originally
odd profile can acquire an even component, so its spatial integral and
hence $I_{j,n}$ become nonzero. Consequently, A2 and A4 can appear in
the $m_y$ map, and O2 and O4 in the $m_x$ map. These lines represent
previously weak \emph{existing} eigenmodes, not additional modes
created by reducing the separation. This behavior is consistent with
the asymmetric profiles in the main manuscript and is not described by
the symmetrized standing-wave approximation.

For the ideal SAF geometry, the integrated
contributions of the two stripes add in a symmetry-allowed polarization.
Thus, local intensity minima at small $d$, including those in the inset
of Fig.~\ref{fig: fmr-spectra-20nm}(b), cannot be attributed to
interstripe cancellation of an allowed mode. They can instead reflect
a small integral within each stripe, arising from cancellations across
the complex transverse mode profile. Variations in amplitude and phase,
mode hybridization, and dipolar pinning may contribute as $d$ changes.
The intensity maps alone do not establish which profile changes cause
a particular minimum.

The symmetry-based selection rules for the two magnetic configurations
are summarized in Table~\ref{tab:sm-fmr-selection-summary}.

\begin{table}[!ht]
\caption{Symmetry selection rules for SAF and SFM
under a spatially uniform transverse microwave field. ``Dark'' denotes
a symmetry-forbidden response; ``Allowed'' means that symmetry does not
require the intensity to vanish. The SFM mode-index classification uses
the approximate transverse parity described in the text.
$^{*}$The SFM O2, O4, O6, $\ldots$ modes are allowed but may produce
very weak or practically invisible lines.}
\label{tab:sm-fmr-selection-summary}
\vspace{3pt}
\footnotesize
\renewcommand{\arraystretch}{1.2}
\begin{tabular*}{\columnwidth}{@{\extracolsep{\fill}}lcc@{}}
\hline\hline
Configuration and modes & $I_{x,n}$ & $I_{y,n}$ \\
\hline
SAF: A1, A2, A3, A4, $\ldots$ & Dark & Allowed \\
SAF: O1, O2, O3, O4, $\ldots$ & Allowed & Dark \\
\hline
SFM: A1, A3, A5, A7, $\ldots$ & Allowed & Allowed \\
SFM: A2, A4, A6, A8, $\ldots$ & Dark & Dark \\
SFM: O1, O3, O5, O7, $\ldots$ & Dark & Dark \\
SFM: O2, O4, O6, O8, $\ldots$ & Allowed$^{*}$ & Allowed$^{*}$ \\
\hline\hline
\end{tabular*}
\par\vspace{4pt}
\noindent\parbox{\columnwidth}{%
\footnotesize%
\leftskip=0pt\relax\rightskip=0pt\relax
\parfillskip=0pt plus 1fil\relax\parindent=0pt\relax
For higher transverse mode orders ($n\gg1$), increasing numbers of
nodes cause cancellation between neighboring lobes of the dynamic
magnetization. Consequently, the spatial integral and $I_{j,n}$
typically become very small for consistently normalized eigenmodes,
even when the modes are symmetry-allowed. This suppression is distinct
from a symmetry-based selection rule.}
\end{table}

\end{document}